\documentclass[11pt,letterpaper]{article}
\usepackage[T1]{fontenc}
\usepackage{lmodern,microtype}
\usepackage[margin=1.12in]{geometry}
\usepackage{amsmath,amssymb,amsthm,mathtools}
\usepackage{algorithm,algpseudocode}
\usepackage{booktabs,tabularx,needspace,graphicx}
\usepackage[dvipsnames]{xcolor}
\usepackage[colorlinks=true,allcolors=MidnightBlue,
  pdfauthor={Tianqi Chen and Huminhao Zhu},
  pdftitle={Online Fair Division with Maximin Share Information}]{hyperref}
\usepackage{doi}
\newcommand{\linelabel}[1]{{\hypersetup{pdfview=FitH}\phantomsection\label{#1}}}
\newtheorem{theorem}{Theorem}[section]
\newtheorem{lemma}[theorem]{Lemma}
\newtheorem{proposition}[theorem]{Proposition}
\newtheorem{corollary}[theorem]{Corollary}
\makeatletter
\renewcommand{\@maketitle}{%
  \newpage
  {\centering
    {\LARGE \@title\par}
    \vskip 1.5em
    {\large\lineskip .5em\begin{tabular}[t]{c}\@author\end{tabular}\par}
  }
  \par\vskip 1.5em}
\makeatother
\title{Online Fair Division with Maximin Share Information}
\author{Tianqi Chen\thanks{School of Mathematical Sciences, Zhejiang University, Hangzhou 310027, P. R. China. Email: \href{mailto:ctq@zju.edu.cn}{\nolinkurl{ctq@zju.edu.cn}}.}
  \and
  Huminhao Zhu\thanks{Department of Computer Science and Engineering, The Ohio State University, Columbus, OH 43210, USA.}}
\date{}
\begin{document}
\maketitle
\begin{abstract}
We study online fair division of indivisible goods among $n\ge2$ agents with additive valuations, when information about their maximin shares (MMS) is supplied in advance. Goods arrive sequentially and must be allocated immediately and irrevocably. We examine how the guarantees achievable by deterministic algorithms depend on the number of agents to be protected and on what MMS information is available. With exact MMS information, the optimal approximation ratio for all agents is $(1+o(1))/\log n$ as $n\to\infty$. The largest number of agents who can be guaranteed their full MMS is exactly $\lceil n/2\rceil$. More generally, the optimal approximation ratio for $p$ agents is $\Theta\!\left(1/(1+\log(n/(n-p+1)))\right)$.

For inexact MMS information, we compare valid upper estimates, valid lower estimates, and supplied intervals of multiplicative width $Q$. When $Q$ is unknown, upper estimates alone cannot ensure a positive approximation at every finite width. Lower estimates alone yield a $(1+o(1))/(Q\log n)$ approximation without knowledge of $Q$, and this inverse-linear dependence on $Q$ is optimal for each fixed $n$. Supplying both interval endpoints improves the optimal dependence on $Q$ to $\Theta_n(Q^{-1/2})$. We also examine information available for only some agents. For goods, even one agent without MMS information rules out a positive approximation guarantee for all agents. For chores, with $1\le k<n$ known shares, the optimal approximation factor is $n/k$ whenever $2k\le n+1$.
\end{abstract}
\section{Introduction}\label{sec:intro}

Online fair division studies how to allocate indivisible goods fairly as they arrive, making immediate and irrevocable decisions without knowledge of future arrivals.
A motivating example is the food-bank problem studied by Aleksandrov et~al.~\cite{food2015}, in which donations must be distributed to charities as they become available.
Consider a food bank serving a fixed group of recipient agencies over repeated allocation periods.
Each arriving package must be assigned to one agency, and its usefulness may differ across recipients: a community kitchen and an agency distributing food parcels may value the same donation differently.
We model each recipient agency as an agent with a nonnegative additive valuation.
The allocator observes every agent's value for the current good, with fairness evaluated after all goods have arrived.

The maximin share (MMS), introduced by Budish~\cite{budish2011}, provides a personal fair-share benchmark that accounts for indivisibility.
An agent's MMS is the largest value she can secure by partitioning all goods into $n$ bundles and receiving her least valuable bundle.
In the food-bank setting, it is the value an agency could guarantee to each of $n$ agencies with the same preferences as its own.
This benchmark depends on both the total value of the supply and its distribution across individual goods.
That distinction matters online: Zhou et~al.~\cite{zhou2023} show that, when $n\ge3$, knowing every agent's exact total value still does not enable a deterministic online algorithm to guarantee a positive MMS approximation ratio for all agents.
This motivates studying what becomes possible when the allocator instead receives information about the MMS values themselves.

Advance knowledge of such a benchmark has a precedent in semi-online scheduling.
When agents have identical additive valuations, their common MMS is the optimal minimum load in machine covering on $n$ identical machines, with job sizes given by item values.
Supplying this optimum before arrival gives the model studied by Azar and Epstein~\cite{ae1998}.
With heterogeneous valuations, each agent's MMS is the covering optimum obtained from her own values, so the supplied information consists of a separate benchmark for each agent.
If all agents have identical additive costs for chores, their common MMS is the optimal makespan.
The related bin-stretching model has a concrete information source: Azar and Regev~\cite{ar2001} consider files transferred between systems, where their previous storage provides a known feasible capacity before the files reach the receiving system.

Repeated food-bank allocations also offer a possible source of MMS predictions.
Nair et~al.~\cite{nair2017} use historical donation records from OzHarvest to forecast food supply by category and donor.
A possible way to obtain MMS predictions is to apply each agency's current valuations to records of all donations received during comparable past periods.
When these records identify the individual goods, the agency can compute or approximate its MMS for each historical supply and use the resulting values to predict its share for the coming period.
These historical benchmarks account for the sizes and composition of the indivisible goods from the agency's perspective.
The resulting numerical estimates can be supplied before allocation begins, while the future goods and their arrival order remain unknown.

We study the power of MMS information in online fair division.
We ask how strong an MMS guarantee can be provided, to how many agents, and with what information about their shares.
With exact information, we investigate the tradeoff between the number of protected agents and the approximation they can receive.
For inexact information, we distinguish valid lower estimates, valid upper estimates, and intervals whose two endpoints are supplied.
We also ask what guarantees for all agents remain achievable when MMS information is available for only some of them.

\subsection{Our Contributions}\label{sec:contributions}

\paragraph{Optimal approximation with exact MMS information.} With exact MMS information, the optimal deterministic MMS approximation ratio for all agents is $(1+o(1))/\log n$ as $n\to\infty$ (Theorems~\ref{r:3.1} and~\ref{r:3.3}).
Algorithm~\ref{alg:wpt} assigns large goods by index and uses weights to compensate agents who may miss more large goods.
The upper bound holds even when every agent's total value and the number of goods are also known in advance.
The same asymptotic characterization was obtained independently in concurrent work by Berlin et~al.~\cite{berlin2026}.

\paragraph{Population--approximation tradeoffs.} For $1\le p\le n$, we study guarantees for $p$ agents, with each agent's MMS computed using $n$ bundles.
The largest number of agents who can be guaranteed their full MMS is exactly $\lceil n/2\rceil$, and an approximation ratio bounded away from zero as $n\to\infty$ is achievable precisely when $n-p=\Omega(n)$.
These conclusions hold both for agents designated in advance and for agents counted as successful after allocation.
Let $D_{n,p}=H_n-H_{n-p}$, with harmonic numbers as defined in Section~\ref{sec:model}.
Both optimal approximation ratios are $\Theta(1/(1+D_{n,p}))$, and both are asymptotic to $1/D_{n,p}$ when $n-p=o(n)$ (Corollary~\ref{r:4.5}).
Our lower and upper bounds differ by a factor of at most $\gamma\approx1.399$ (Theorem~\ref{r:4.4}).
Algorithm~\ref{alg:wpt} achieves the lower bound using only the designated agents' shares, with parameters chosen for $n$ and $p$ (Theorem~\ref{r:4.1}).
The upper bounds remain valid even when all shares, total values, and the number of goods are announced in advance (Theorems~\ref{r:4.2} and~\ref{r:4.3}).

\paragraph{Inexact MMS information.} We compare valid upper estimates, valid lower estimates, and supplied intervals of multiplicative width at most $Q$ for the agents' true MMS values.
When only one endpoint is supplied, the width is unknown to the algorithm.
Upper estimates alone cannot ensure a positive approximation ratio at every finite width (Theorem~\ref{r:5.1}).
Lower estimates alone allow Algorithm~\ref{alg:wpt} to achieve $(1+o(1))/(Q\log n)$ without knowing $Q$, with the $o(1)$ term depending only on $n$.
For each fixed $n$, the inverse-linear dependence on $Q$ is optimal for an algorithm that must work at every width (Theorems~\ref{r:5.2} and~\ref{r:5.3}).
Moreover, the optimal coefficient of a $1/Q$ guarantee holding for all widths is asymptotic to $1/\log n$ (see Section~\ref{sec:lower-est}, using Theorems~\ref{r:3.1}, \ref{r:3.3}, and~\ref{r:5.3}).

Supplying both interval endpoints improves the optimal dependence on $Q$ to $\Theta_n(Q^{-1/2})$ as $Q\to\infty$ for each fixed $n$.
Algorithm~\ref{alg:two-threshold} achieves an approximation ratio of $1/[1+3(n-1)\sqrt Q]$ by using two allocation thresholds, and our upper bound establishes the optimal square-root dependence (Theorems~\ref{r:5.4} and~\ref{r:5.7}).

\paragraph{Partial MMS information for goods and chores.} We require guarantees for all agents when exact MMS information is available for only $k<n$ of them.
For goods, even one agent without share information rules out a positive MMS approximation ratio for all agents (Theorem~\ref{r:6.1}).
For chores and $1\le k<n$, Algorithm~\ref{alg:partial-chores} achieves an approximation factor of $n/k$ when $2k\le n+1$ and $2-1/\lceil(n+1)/2\rceil$ otherwise.
Lower bounds of $n/k$ and $3/2$ establish optimality in the first range and constrain the remaining range (Theorem~\ref{r:6.3}).
In particular, a constant approximation factor independent of $n$ is achievable precisely when $k=\Omega(n)$.

\subsection{Related Work}\label{sec:related}

\paragraph{Maximin-share approximation.} Budish~\cite{budish2011} introduced the maximin-share benchmark for allocating indivisible goods.
Kurokawa et~al.~\cite{kpw2018} showed that MMS allocations need not exist under additive valuations, but every instance admits a $2/3$-MMS allocation.
Subsequent work has improved the approximation guarantee, including the strongly polynomial-time $7/9$-approximation algorithm of Huang and Zhou~\cite{hz2026}.
Recent results establish a stronger asymptotic picture.
Feige and Grinberg~\cite{fgmany2026} prove that, for every fixed $\varepsilon>0$, every instance with sufficiently many agents admits a $(1-\varepsilon)$-MMS allocation.
Lin et~al.~\cite{lin2026} independently establish this guarantee and provide a polynomial-time algorithm.
Thus, the optimal offline approximation approaches $1$ as the number of agents grows.

\paragraph{Online fair division.} The food-bank model of Aleksandrov et~al.~\cite{food2015} is an early example of online allocation of indivisible goods, and Aleksandrov and Walsh~\cite{aw2020} survey the broader area.
Without information about future valuations, Neoh and Teh~\cite{nt2026} and Du and Sun~\cite{ds2026} show that deterministic online algorithms cannot guarantee a positive constant approximation to proportionality up to one good (PROP1), even for a fixed number of agents.
Against oblivious adversaries, randomized algorithms achieve high-probability PROP1 guarantees, as studied by Choo et~al.~\cite{choo2026}, Chen and Long~\cite{cl2026}, and Cohen et~al.~\cite{ctw2026}.

Another line of work examines how advance information changes the achievable guarantees.
Zhou et~al.~\cite{zhou2023} show that knowing every agent's total value does not suffice for any positive common MMS guarantee when $n\ge3$, whereas the optimal guarantee for two agents is $1/2$.
Chen and Tan~\cite{ct2026} study the effects of normalization information across several fairness notions and valuation classes.
Choo et~al.~\cite{choo2026} show that exact maximum single-item values also fail to yield a positive common MMS guarantee.
For PROP1, however, such information permits constant approximations, as shown by Neoh and Teh~\cite{nt2026} and Du and Sun~\cite{ds2026}.
Neoh et~al.~\cite{neoh2026} consider frequency information, which specifies the multiset of values that each agent assigns to future goods without revealing their arrival order or the correspondence between different agents' values.
They show that this information suffices to realize any share guarantee that is feasible offline.
Building on this model, Neoh and Teh~\cite{ntfreq2026} characterize when a positive approximation to envy-freeness up to one good (EF1) is possible: such a guarantee exists for up to four agents, but not for five or more.

In independent and concurrent work, Berlin et~al.~\cite{berlin2026} study the power of MMS information in online fair division.
Both works establish the asymptotically optimal $(1+o(1))/\log n$ deterministic guarantee for all agents under individual arrivals.
Their work examines how the attainable guarantees depend on the arrival model and valuation structure, with results for batched arrivals and identical valuations.
They also obtain guarantees for approximate MMS information by scaling valid lower estimates.
Our focus is on the relationship between the strength of the fairness guarantee, the number of agents to be protected, and the information supplied.
We quantify the tradeoff between the number of protected agents and their approximation guarantee, establish the optimal dependence on uncertainty for different interval-endpoint models, and analyze the effect of knowing the MMS values of only some agents.

\paragraph{Population guarantees.} Hosseini and Searns~\cite{hs2021} study MMS guarantees that jointly specify how many agents are protected and what approximation each receives.
Their framework includes guarantees for an arbitrary set of agents designated before allocation, with each agent's benchmark still evaluated for the original population.
More recently, a consequence of Feige and Grinberg~\cite{fg2026} is that every member of any designated set of $n-O(\log^2 n)$ agents can receive her full MMS offline.

\paragraph{Predictions and uncertain information.} Learning-augmented algorithms use predictions to improve online performance while quantifying the effect of prediction errors.
Early examples include the caching algorithms of Lykouris and Vassilvitskii~\cite{lv2018} and the algorithms for ski rental and non-clairvoyant scheduling of Purohit et~al.~\cite{psk2018}.
These works seek improved performance with accurate predictions while retaining guarantees when predictions are inaccurate.
In online allocation, Banerjee et~al.~\cite{bggj2022} use predicted total utilities to approximate Nash social welfare for divisible resources.
For indivisible goods, Melissourgos and Protopapas~\cite{mp2025} study predictions of valuation vectors for envy-freeness up to any good (EFX).

A closely related interval model appears in the work of Neoh et~al.~\cite{neoh2026}: when each agent's total value lies in a supplied interval, their PROP1 guarantee depends on the ratio of the lower endpoint to the upper endpoint.
Daneshvaramoli et~al.~\cite{daneshvaramoli2025} study online knapsack with a valid interval containing the minimum unit value of an item selected by an offline optimal fractional solution.
Their guarantees depend on the ratio between the interval endpoints, providing another example of measuring prediction uncertainty through multiplicative interval width.
Sun et~al.~\cite{sun2024} also study prediction intervals with probabilistic guarantees.

\section{Model and Preliminaries}\label{sec:model}

\paragraph{Online allocation.} Let $N=[n]=\{1,\ldots,n\}$ be a fixed set of $n\ge2$ agents and let $M=\{g_1,\ldots,g_m\}$ be a finite set of indivisible goods, indexed in their arrival order. Each agent $i$ has a nonnegative additive valuation $v_i$, so $v_i(S)=\sum_{g\in S}v_i(g)$ for every $S\subseteq M$, including $v_i(\varnothing)=0$. We refer to one agent's values across the goods as her valuation row.

Goods arrive one at a time. Upon the arrival of $g_t$, the algorithm observes the full value vector $(v_1(g_t),\ldots,v_n(g_t))$ and must immediately and irrevocably assign $g_t$ to exactly one agent. We consider deterministic algorithms and allow an adaptive adversary to choose each arriving good's value vector based on the algorithm's previous allocation decisions. The number of agents $n$ is known in advance, whereas the number of goods $m$ is unknown unless explicitly announced. Ties are broken by the smallest agent index unless specified otherwise.

Write $A_i$ for agent $i$'s final bundle. All guarantees are evaluated on the final allocation $(A_1,\ldots,A_n)$. For any fixed deterministic algorithm, a finite adaptive construction can be simulated in advance to produce a fixed input sequence.

\paragraph{Maximin shares and approximation.} Let $\Pi_n(M)$ be the set of partitions of $M$ into $n$ bundles, allowing empty bundles. Agent $i$'s maximin share (MMS) is
\[
\mu_i=\max_{\mathcal P\in\Pi_n(M)}\min_{B\in\mathcal P}v_i(B).
\]
The maximum is attained because $M$ is finite, giving an $n$-bundle witness partition in which each bundle is worth at least $\mu_i$. The benchmark always uses the original number $n$ of agents, including when the guarantee covers only a subset of them or only some shares are disclosed.

For $\alpha\in[0,1]$, an allocation is $\alpha$-MMS if $v_i(A_i)\ge\alpha\mu_i$ for every agent $i$. An algorithm has an MMS approximation guarantee of $\alpha$ if it produces such an allocation on every admissible input. Agents with zero MMS satisfy the requirement automatically. Throughout, $\log$ denotes the natural logarithm. For each integer $r\ge1$, let $H_r=\sum_{j=1}^{r}1/j$ be the $r$th harmonic number, and set $H_0=0$.

\paragraph{Information and normalization.} Each section specifies the information supplied before the first good arrives and the promises it satisfies. Every continuation in an adversarial construction must satisfy the initial announcements. When an agent's exact positive MMS is supplied, we may use it as her unit of value, dividing her singleton values and any announced quantities in the same units by that share. We retain the notation $v_i$, and the normalized MMS is then $\mu_i=1$. Any scaling based on inexact information is specified as part of the corresponding algorithm.

\begin{lemma}[Value remaining after deleting goods]\label{lem:deletion}
For every agent $i$ and every set $D\subseteq M$ with $|D|=h<n$, we have
\[
v_i(M\setminus D)\ge(n-h)\mu_i.
\]

\end{lemma}
\begin{proof} Take a partition $\mathcal P\in\Pi_n(M)$ attaining $\mu_i$. The $h$ deleted goods intersect at most $h$ bundles of $\mathcal P$, so at least $n-h$ bundles remain intact. Each of these bundles is worth at least $\mu_i$, giving the claimed inequality. \end{proof}

\section{Exact MMS Information}\label{sec:exact}

With every agent's exact MMS supplied before the first arrival, the optimal deterministic MMS approximation ratio is $(1+o(1))/\log n$ as $n\to\infty$. The algorithmic guarantee and harmonic upper bound establishing this characterization were also obtained independently in concurrent work by Berlin et al.~\cite{berlin2026}. We give complete proofs in a form that also supports our population guarantees and results for inexact MMS information.

\subsection{A Weighted-Priority Algorithm}\label{sec:wpt}

For $n\ge2$, define $z_n>0$ and $a_n$ by
\begin{equation}\label{eq:wpt-weights}
\sum_{j=1}^{n}\frac1{1+jz_n}=1,
\qquad
a_n=\frac1{1+z_n}.
\end{equation}
The sum is continuous and strictly decreasing from $n$ to zero, so the positive root exists and is unique.

\begin{theorem}[Guarantee for all agents]\label{r:3.1}
For $n\ge2$, with exact MMS information for all agents, a deterministic online algorithm gives each agent $i$ value at least $a_n\mu_i$, where $a_n\sim1/\log n$.
\end{theorem}

We state the allocation rule for an ordered subset of $p$ agents, relabeled $1,\ldots,p$, with a threshold $a\in(0,1]$ and positive weights $w_1,\ldots,w_p$. Each application specifies the subset, the units of value, and the parameters.

All selected agents are initially active. An agent becomes inactive as soon as her accumulated utility reaches $a$. If an arriving good is worth at least $a$ to some active agent, the algorithm assigns it to the highest-index such agent. Otherwise, if an active agent remains, it assigns the good to an active agent maximizing $w_iv_i(g)$. Once all selected agents are inactive, subsequent goods are assigned to agent $1$.

\begin{algorithm}[htbp]
\caption{Weighted-Priority Threshold}\label{alg:wpt}
\begin{algorithmic}[1]
\Require Ordered agents $1,\ldots,p$, threshold $a\in(0,1]$, positive weights $w_1,\ldots,w_p$.
\State $S\gets[p]$ and $u_i\gets0$ for every $i\in[p]$.
\For{each arriving good $g$}
    \State $G\gets\{i\in S:v_i(g)\ge a\}$.
    \If{$G\ne\varnothing$}\Comment{Large-good priority}
        \State $j\gets\max G$.
    \ElsIf{$S\ne\varnothing$}\Comment{Weighted rule}
        \State Choose the smallest $j\in S$ maximizing $w_jv_j(g)$.
    \Else\Comment{Fallback}
        \State $j\gets1$.
    \EndIf
    \State Assign $g$ to $j$ and set $u_j\gets u_j+v_j(g)$.
    \If{$j\in S$ and $u_j\ge a$}
        \State $S\gets S\setminus\{j\}$.
    \EndIf
\EndFor
\end{algorithmic}
\end{algorithm}

A good worth at least $a$ to an active agent $i$ can be assigned to someone else only if that agent has a larger index and becomes inactive immediately. Thus at most $p-i$ such goods can go to other agents while $i$ remains active. For goods assigned by the weighted rule, the comparison $w_iv_i(g)\le w_jv_j(g)$ bounds her value in terms of the recipient $j$'s value.

We analyze the rule for any number $p$ of selected agents whose MMS values are at least $1$. This formulation also supports population guarantees and allocation using lower estimates of the MMS values.

\begin{lemma}[Weighted-priority guarantee]\label{r:3.2}
Let $1\le p\le n$, and suppose that each selected agent $i\in[p]$ has $n$-agent MMS $\mu_i\ge1$. If $a\in(0,1]$ and the positive weights satisfy
\[
\sum_{j=1}^{p}w_j\le1,
\qquad
\frac a{w_i}+(i-1)a\le n-p+i
\quad(i\in[p]),
\]
then Algorithm~\ref{alg:wpt} gives every selected agent value at least $a$.
\end{lemma}

\begin{proof} Suppose that some selected agent $i$ finishes with value less than $a$. Since valuations are nonnegative, she remains active throughout the allocation. Every good is therefore assigned to an active selected agent, and no agent receives further goods after becoming inactive.

For each selected agent $j$ who reaches the threshold, let $e_j$ be the good that first brings her utility to at least $a$, and let $R_j$ be her bundle immediately before receiving $e_j$. For each selected agent who never reaches the threshold, let $R_j=A_j$. In either case, $v_j(R_j)<a$, and every good received by $j$ belongs to $R_j$ or is $e_j$.

Every good in $R_j$ was assigned by the weighted rule, since the large-good priority rule immediately makes its recipient inactive. Agent $i$ was active at each such allocation, so $w_iv_i(g)\le w_jv_j(g)$ for every $g\in R_j$. Summing gives
\[
\sum_{j=1}^{p}v_i(R_j)
\le \frac1{w_i}\sum_{j=1}^{p}w_jv_j(R_j)
<\frac a{w_i}\sum_{j=1}^{p}w_j
\le\frac a{w_i}.
\]

Let $D$ consist of those threshold-crossing goods $e_j$ for which $v_i(e_j)\ge a$, and put $h=|D|$. When any such good arrived, agent $i$ qualified for the large-good priority rule. Its recipient therefore had an index greater than $i$, since receiving the good herself would have made $i$ inactive. Each agent crosses the threshold at most once, so $h\le p-i$.

Agent $i$ never reaches the threshold, so there are at most $p-1$ threshold-crossing goods. After deleting $D$, at most $p-1-h$ remain, each worth less than $a$ to $i$. Together with the sets $R_j$, these account for all remaining goods. Thus
\[
\begin{aligned}
v_i(M\setminus D)
&<\frac a{w_i}+(p-1-h)a\\
&\le n-p+i+(p-i-h)a\\
&=n-h-(p-i-h)(1-a)\\
&\le n-h.
\end{aligned}
\]
The last inequality uses $h\le p-i$ and $a\le1$. Since $\mu_i\ge1$, Lemma~\ref{lem:deletion} gives $v_i(M\setminus D)\ge(n-h)\mu_i\ge n-h$, a contradiction. \end{proof}

For $p=n$, balancing the inequalities in Lemma~\ref{r:3.2} gives
\[
\frac a{w_i}+(i-1)a=i,
\qquad
w_i=\frac{a}{i-(i-1)a}
=\frac1{1+i(1/a-1)}.
\]
Requiring the weights to sum to $1$ yields \eqref{eq:wpt-weights}, with $a=a_n$ and $w_i=(1+iz_n)^{-1}$.

\begin{proof}[Proof of Theorem~\ref{r:3.1}] Agents with zero MMS satisfy the desired guarantee under every allocation. Let $s$ be the number of agents with positive MMS. If $s=0$, allocate arbitrarily. If $s=1$, give all goods to the unique positive-share agent.

Suppose $s\ge2$. Use each selected agent's MMS as her unit of value. Relabel these agents in their original relative order and run Algorithm~\ref{alg:wpt} with threshold $a_s$ and weights $w_i=(1+iz_s)^{-1}$ for $i\in[s]$. These weights sum to $1$ and satisfy
\[
\frac{a_s}{w_i}+(i-1)a_s=i\le n-s+i.
\]
Lemma~\ref{r:3.2} with $p=s$ therefore gives every selected agent value at least $a_s$ in her normalized units.

For fixed $z>0$, increasing the number of terms increases the sum defining $z_n$. Since the sum is strictly decreasing in $z$, we have $z_s\le z_n$, and hence $a_s\ge a_n$. Restoring the original units proves that every agent receives at least $a_n\mu_i$.

To establish the asymptotic guarantee, compare denominators term by term to obtain
\[
\frac{H_n}{1+z_n}
\le\sum_{j=1}^{n}\frac1{1+jz_n}
=1
\le\frac{H_n}{z_n}.
\]
Consequently, $H_n-1\le z_n\le H_n$ and $1/(1+H_n)\le a_n\le1/H_n$. Since $H_n\sim\log n$, we obtain $a_n\sim1/\log n$. \end{proof}

With only the agents' total values known, the optimal deterministic MMS guarantee is zero for $n\ge3$ and $1/2$ for $n=2$~\cite{zhou2023}. Exact MMS information enables a positive guarantee for every $n\ge3$. For two agents, our algorithm achieves $a_2=2-\sqrt2>1/2$, which also strictly improves on the optimal guarantee with known total values.

\subsection{A Matching Asymptotic Impossibility}\label{sec:harmonic}

\begin{theorem}[Harmonic upper bound for all agents]\label{r:3.3}
For $n\ge2$, no deterministic online algorithm with exact MMS information can guarantee an MMS approximation ratio greater than $1/H_n$, even when all total values and the number of goods are also given in advance.
\end{theorem}

The following construction forces at least $q+1$ agents below a common target approximation ratio. Taking $q=0$ proves Theorem~\ref{r:3.3}, while allowing $q>0$ yields upper bounds on how many agents can attain a prescribed approximation. Each agent's value for a new good depends on how many goods she has already received, keeping her actual utility small. Meanwhile, we maintain a separate partition of the prefix for each agent. A Cauchy--Schwarz inequality forces sufficiently many agents to accumulate enough nearly full bundles, so that the completion goods leave at least $q+1$ agents below the target.

\begin{lemma}[Harmonic adversarial construction]\label{r:3.4}
Let $n\ge2$ and $q\in\{0,\ldots,n-1\}$. For every deterministic online algorithm $\mathcal A$ and every $\alpha>1/(H_n-H_q)$, there exists a finite instance in which every agent has MMS $1$ and total value $n$, but at least $q+1$ agents receive value strictly less than $\alpha$. This holds even when all MMS values, total values, and the number of goods are announced in advance.
\end{lemma}

\begin{proof} Fix $\mathcal A$, $q$, and $\alpha>1/(H_n-H_q)$, and put $D=H_n-H_q$. For a positive integer $m_0$, define
\[
L_{m_0}=\sum_{t=0}^{m_0-1}\frac1{n-q+t}.
\]
Since $L_{m_0}\to\infty$ and $0\le H_{m_0}-L_{m_0}\le H_{n-q-1}$, we have
\[
\frac{H_{m_0}+n}{D L_{m_0}}
=
\frac1D+\frac{H_{m_0}-L_{m_0}+n}{D L_{m_0}}
\longrightarrow\frac1D.
\]
Choose $m_0$ large enough that
\[
\delta=\frac1{D L_{m_0}}<1,
\qquad
\delta(H_{m_0}+n)<\alpha.
\]
Announce $m=m_0+n$ goods, total value $n$, and MMS $1$ for every agent.

For each agent $i$, maintain $n$ ordered witness bundles $B_{i,1},\ldots,B_{i,n}$, initially empty. Let $b_i(t)$ be the number of closed bundles after $t$ prefix goods, and let $k_i(t)$ be the number of these goods actually assigned to $i$. Initially, $b_i(0)=k_i(0)=0$. The next prefix good has values
\[
v_i(g_{t+1})=
\begin{cases}
\dfrac{\delta}{1+k_i(t)},& b_i(t)<n,\\[6pt]
0,& b_i(t)=n.
\end{cases}
\]
Thus every prefix good is worth at most $\delta$ to every agent.

For an agent whose bundles are not all closed, insert the arriving good into her first unclosed bundle, closing it as soon as its value reaches $1-\delta$. Once all her bundles are closed, every subsequent prefix good has value zero to her and is inserted into her first bundle. This convention ensures that her $n$ bundles continue to partition the entire prefix.

Stop the prefix as soon as, for some $j\in[n-q]$, at least $n-j+1$ agents have each closed at least $q+j$ bundles. The construction is capped at $m_0$ prefix goods; we will prove that the stopping condition must hold by then.

\par\medskip
\needspace{6\baselineskip}\noindent\textbf{Adversarial prefix construction}
\begin{algorithmic}[1]
\Require $n,q,m_0,\delta$, and a deterministic online algorithm $\mathcal A$.
\State $k_i,b_i\gets0$ and $B_{i,\ell}\gets\varnothing$ for all $i,\ell\in[n]$.
\For{$t=0,\ldots,m_0-1$}
    \State Set $v_i(g_{t+1})\gets\delta/(1+k_i)$ if $b_i<n$, and $0$ otherwise, for all $i$.
    \State Present $g_{t+1}$ and observe its recipient $r$ chosen by $\mathcal A$.
    \State $k_r\gets k_r+1$.
    \For{$i\in[n]$}
        \If{$b_i<n$}
            \State $\ell\gets b_i+1$ and $B_{i,\ell}\gets B_{i,\ell}\cup\{g_{t+1}\}$.
            \If{$v_i(B_{i,\ell})\ge 1-\delta$}
                \State $b_i\gets b_i+1$.
            \EndIf
        \Else
            \State $B_{i,1}\gets B_{i,1}\cup\{g_{t+1}\}$.
        \EndIf
    \EndFor
    \If{some $j\in[n-q]$ satisfies $|\{i\in[n]: b_i\ge q+j\}|\ge n-j+1$}
        \State Stop the prefix.
    \EndIf
\EndFor
\end{algorithmic}
\medskip

Before a good is inserted into an unclosed bundle, that bundle has value less than $1-\delta$. Since the good is worth at most $\delta$, every witness bundle has value at most $1$, and every closed bundle has value at least $1-\delta$. Subsequent insertions into an already closed first bundle have value zero and preserve these bounds.

Let $u_i(t)$ denote agent $i$'s actual utility after $t$ prefix goods. Her $r$th receipt is worth $\delta/r$ if her bundles have not all been closed, and zero otherwise. Hence, throughout the construction,
\[
u_i(t)\le\sum_{r=1}^{k_i(t)}\frac{\delta}{r}
=\delta H_{k_i(t)}
\le\delta H_{m_0}.
\]

We next show that the stopping condition is reached within $m_0$ steps. Suppose otherwise, and choose a permutation $i_1,\ldots,i_n$ of the agents satisfying
\[
b_{i_1}(m_0)\le\cdots\le b_{i_n}(m_0).
\]
For every $j\in[n-q]$, we must have $b_{i_j}(m_0)\le q+j-1$. Otherwise, the $n-j+1$ agents at ranks $j,\ldots,n$ would each have at least $q+j$ closed bundles, triggering the stopping condition. In particular, $b_{i_j}(m_0)<n$, so none of these first $n-q$ agents has exhausted her witness bundles at any earlier step.

Write $T_i(t)=\sum_{s=1}^{t}v_i(g_s)$ for agent $i$'s value for the entire prefix. Each closed bundle is worth at most $1$, and the current unclosed bundle is worth less than $1-\delta<1$. Therefore,
\[
T_{i_j}(m_0)<b_{i_j}(m_0)+1\le q+j
\qquad(j\in[n-q]).
\]

On the other hand, for each $t=0,\ldots,m_0-1$, the valuation rule and Cauchy--Schwarz give
\[
\begin{aligned}
\sum_{j=1}^{n-q}\frac{v_{i_j}(g_{t+1})}{(q+j)^2}
&=
\delta\sum_{j=1}^{n-q}
\frac{(1/(q+j))^2}{1+k_{i_j}(t)}\\
&\ge
\delta\,
\frac{\left(\sum_{j=1}^{n-q}1/(q+j)\right)^2}
     {\sum_{j=1}^{n-q}(1+k_{i_j}(t))}\\
&=
\frac{\delta D^2}{n-q+\sum_{j=1}^{n-q}k_{i_j}(t)}\\
&\ge
\frac{\delta D^2}{n-q+t}.
\end{aligned}
\]
The last inequality uses $\sum_{j=1}^{n-q}k_{i_j}(t)\le t$, since exactly $t$ prefix goods have been allocated. Summing over the prefix yields
\[
\begin{aligned}
\sum_{j=1}^{n-q}\frac{T_{i_j}(m_0)}{(q+j)^2}
&=
\sum_{j=1}^{n-q}\frac1{(q+j)^2}
\sum_{t=0}^{m_0-1}v_{i_j}(g_{t+1})\\
&=
\sum_{t=0}^{m_0-1}
\sum_{j=1}^{n-q}\frac{v_{i_j}(g_{t+1})}{(q+j)^2}\\
&\ge
\delta D^2\sum_{t=0}^{m_0-1}\frac1{n-q+t}\\
&=
\delta D^2L_{m_0}
=
D.
\end{aligned}
\]
But the preceding bounds on the $T_{i_j}(m_0)$ imply
\[
\sum_{j=1}^{n-q}\frac{T_{i_j}(m_0)}{(q+j)^2}
<
\sum_{j=1}^{n-q}\frac1{q+j}
=
D,
\]
a contradiction. Thus the prefix stops after some $t\le m_0$ goods.

We now complete the instance. Let $B_{i,1},\ldots,B_{i,n}$ denote agent $i$'s witness bundles at termination, including any unused empty bundles. Append $n$ goods $h_1,\ldots,h_n$ with values
\[
v_i(h_\ell)=1-v_i(B_{i,\ell})
\qquad(i,\ell\in[n]),
\]
followed by $m_0-t$ all-zero goods. These values are nonnegative because every witness bundle has value at most $1$. For each agent $i$, the bundles $B_{i,\ell}\cup\{h_\ell\}$, $\ell\in[n]$, all have value exactly $1$. Placing the zero goods arbitrarily therefore gives an $n$-bundle partition witnessing $\mu_i\ge1$. Her total value is $n$, so also $\mu_i\le1$. Consequently, every agent has MMS $1$ and total value $n$, and the instance contains exactly $m_0+n$ goods.

Let $j\in[n-q]$ witness the stopping condition, and choose a set $S$ of $n-j+1$ agents who have each closed at least $q+j$ bundles. For every $i\in S$, the first $q+j$ completion goods are each worth at most $\delta$, since their corresponding witness bundles have value at least $1-\delta$. The remaining $n-q-j$ completion goods can reach at most $n-q-j$ distinct agents. Thus at least
\[
|S|-(n-q-j)=(n-j+1)-(n-q-j)=q+1
\]
agents in $S$ receive none of these remaining goods. Every such agent $i$ finishes with
\[
v_i(A_i)
\le u_i(t)+(q+j)\delta
\le\delta(H_{m_0}+n)
<\alpha
=\alpha\mu_i.
\]

Every prefix good's entire value vector is determined by earlier allocation decisions before that good is assigned. For the fixed deterministic algorithm, the construction can therefore be simulated to produce a finite input sequence. The completion realizes all announced MMS values, total values, and the number of goods. This proves the lemma. \end{proof}

\begin{proof}[Proof of Theorem~\ref{r:3.3}] Apply Lemma~\ref{r:3.4} with $q=0$. For every deterministic online algorithm and every $\alpha>1/H_n$, the resulting instance contains an agent $i$ with $v_i(A_i)<\alpha\mu_i$, even with the additional information stated in the theorem. Thus no such algorithm can guarantee an MMS approximation ratio greater than $1/H_n$. \end{proof}

The lower bound $a_n$ from Theorem~\ref{r:3.1} and the upper bound $1/H_n$ are both asymptotic to $1/\log n$ as $n\to\infty$.

\section{Population--Approximation Tradeoffs}\label{sec:population}

Suppose that all agents' exact MMS values are supplied before the first arrival. For $1\le p\le n$, we ask what MMS approximation ratio can be guaranteed to $p$ agents. Each agent's MMS is still computed by partitioning all goods into $n$ bundles.

Let $A_{\mathrm{des}}(n,p)$ be the supremum of $\alpha\in[0,1]$ for which a deterministic online algorithm can guarantee $v_i(A_i)\ge\alpha\mu_i$ on every input to every member of any designated set of $p$ agents, specified before the first arrival. Let $A(n,p)$ be the corresponding supremum when the algorithm must ensure that at least $p$ agents satisfy this inequality, with success counted after the allocation. Thus $A_{\mathrm{des}}(n,p)\le A(n,p)$.

Let $q=n-p$ denote the maximum number of agents allowed to fall short of the target, and set $D_{n,p}=H_n-H_q$. Both optimal approximation ratios are $\Theta(1/(1+D_{n,p}))$, and full MMS can be guaranteed to $p$ agents exactly when $p\le\lceil n/2\rceil$. Our algorithmic guarantees require only the designated agents' MMS values. The upper bounds hold even when all agents' MMS values, total values, and the number of goods are supplied in advance.

\subsection{Guarantees for Designated Agents}\label{sec:pop-designated}

Fix a designated set of $p$ agents, indexed $1,\ldots,p$, and recall that $q=n-p$. For a target $a\in(0,1]$, define
\[
w_i(a)=\frac{a}{q+i-(i-1)a}
\qquad(i\in[p]).
\]
These weights satisfy
\[
\frac{a}{w_i(a)}+(i-1)a=q+i=n-p+i,
\]
which is the individual weight condition in Lemma~\ref{r:3.2}. We therefore choose the largest target for which the weights sum to at most $1$.

Set $a_{n,p}=1$ if $p\le q+1$. Otherwise, let $a_{n,p}\in(0,1)$ be the unique solution of
\[
\sum_{i=1}^{p}
\frac{a_{n,p}}{q+i-(i-1)a_{n,p}}
=1.
\]
To justify this definition, each summand is continuous and strictly increasing in $a\in[0,1]$. Their sum is $0$ at $a=0$ and $p/(q+1)$ at $a=1$. Thus $a_{n,p}$ is well defined and is the largest $a\in(0,1]$ satisfying $\sum_{i=1}^{p}w_i(a)\le1$.

\begin{theorem}[Guarantee for designated agents]\label{r:4.1}
For every $1\le p\le n$, Algorithm~\ref{alg:wpt} can be implemented using only the exact MMS values of a designated set of $p$ agents to guarantee $v_i(A_i)\ge a_{n,p}\mu_i$ for every designated agent $i$. Consequently, $A_{\mathrm{des}}(n,p)\ge a_{n,p}$. Moreover,
\[
\begin{aligned}
a_{n,p}
&\ge\min\left\{1,\frac{q+1}{p}\right\},\\
a_{n,p}
&\ge\min\left\{
1,\frac{1}{D_{n,p}+(p-1)/n}
\right\}
\ge\frac{1}{1+D_{n,p}}.
\end{aligned}
\]
\end{theorem}

\begin{proof}
Set $a=a_{n,p}$. Designated agents with zero MMS satisfy the desired guarantee automatically. If all designated agents have zero MMS, allocate arbitrarily. Otherwise, let $i_1<\cdots<i_s$ be the indices of the designated agents with positive MMS. Use each selected agent's supplied share as her unit of value.

Run Algorithm~\ref{alg:wpt} on these $s$ agents in their original relative order, with threshold $a$ and weights $w_{i_1}(a),\ldots,w_{i_s}(a)$. The weights retain their values from the original designated set. Their sum is at most $1$. After relabeling the selected agents by $r=1,\ldots,s$, we have
\[
\begin{aligned}
\frac{a}{w_{i_r}(a)}+(r-1)a
&=q+i_r-(i_r-r)a\\
&=n-p+r+(i_r-r)(1-a)\\
&\le n-s+r,
\end{aligned}
\]
where the last inequality uses $i_r-r\le p-s$ and $0<a\le1$. Applying Lemma~\ref{r:3.2} with $s$ selected agents and $n$ bundles in each MMS partition gives each selected agent value at least $a$ in the scaled units. Thus $v_i(A_i)\ge a\mu_i$ in the original units. The implementation uses only the MMS values of the designated agents, so $A_{\mathrm{des}}(n,p)\ge a_{n,p}$.

We next establish the explicit estimates by exhibiting feasible targets. For every $a\in(0,1]$,
\[
q+i-(i-1)a
=q+1+(i-1)(1-a)
\ge q+1.
\]
Hence
\[
\sum_{i=1}^{p}w_i(a)
\le\frac{pa}{q+1}.
\]
Taking $a=\min\{1,(q+1)/p\}$ makes the right-hand side at most $1$, proving the first estimate.

For the second estimate, set
\[
a_0=
\min\left\{
1,\frac{1}{D_{n,p}+(p-1)/n}
\right\}.
\]
Since $(i-1)/(q+i)\le(p-1)/n$ for every $i\in[p]$,
\[
a_0\left(D_{n,p}+\frac{i-1}{q+i}\right)
\le
a_0\left(D_{n,p}+\frac{p-1}{n}\right)
\le1.
\]
Rearranging gives
\[
q+i-(i-1)a_0
\ge a_0(q+i)D_{n,p}.
\]
Using $D_{n,p}=\sum_{i=1}^{p}1/(q+i)$, we obtain
\[
\begin{aligned}
\sum_{i=1}^{p}w_i(a_0)
&=\sum_{i=1}^{p}
\frac{a_0}{q+i-(i-1)a_0}\\
&\le
\frac1{D_{n,p}}\sum_{i=1}^{p}\frac1{q+i}
=1.
\end{aligned}
\]
Thus $a_0$ is feasible and $a_{n,p}\ge a_0$. Finally, $(p-1)/n\le1$ implies $a_0\ge1/(1+D_{n,p})$.
\end{proof}

The condition $p\le q+1$ is equivalent to $p\le\lceil n/2\rceil$. Thus any designated set of at most $\lceil n/2\rceil$ agents can receive full MMS. At the other endpoint, $a_{n,n}=a_n$: setting $q=0$ and $z=1/a_{n,n}-1$ turns the defining equation into~\eqref{eq:wpt-weights}. The same allocation rule therefore covers both the full-MMS population guarantee and the all-agent approximation guarantee from Section~\ref{sec:exact}.

\subsection{Upper Bounds}\label{sec:pop-upper}

\begin{theorem}[Harmonic upper bound]\label{r:4.2}
For every $1\le p\le n$,
\[
A(n,p)\le
\min\left\{1,\frac1{D_{n,p}}\right\}.
\]
This bound holds even when all total values and the number of goods are also announced in advance.
\end{theorem}

\begin{proof}
If $D_{n,p}\le1$, the bound follows from $A(n,p)\le1$. Fix any deterministic algorithm and any $\alpha>1/D_{n,p}$. Apply Lemma~\ref{r:3.4} with $q=n-p$. The resulting instance has MMS $1$ for every agent, and at least $q+1$ agents receive value strictly less than $\alpha$. Thus at most $n-(q+1)=p-1$ agents attain the target $\alpha\mu_i$. Since $\alpha>1/D_{n,p}$ was arbitrary, $A(n,p)\le1/D_{n,p}$. The additional announcements are covered by the lemma.
\end{proof}

The harmonic upper bound can equal $1$ even when $p>\lceil n/2\rceil$. The next result rules out full MMS throughout this range. It also shows that requiring more than half the agents by a fixed proportion keeps the attainable approximation ratio bounded away from $1$, independently of $n$.

\begin{theorem}[Upper bounds near full MMS]\label{r:4.3}
For every $p>\lceil n/2\rceil$, we have $A(n,p)<1$. Moreover, for every fixed $\varepsilon\in(0,1/2]$, there exists $\Delta_\varepsilon>0$, independent of $n$, such that $A(n,p)\le1-\Delta_\varepsilon$ whenever $p\ge(1/2+\varepsilon)n$ and $n$ is sufficiently large. Both statements hold even when all total values and the number of goods are also announced in advance.
\end{theorem}

\begin{proof}
Fix $n\ge2$, $\lceil n/2\rceil<p\le n$, and a deterministic online algorithm $\mathcal A$. Set $b=p-\lceil n/2\rceil\ge1$ and $K=\lceil2n/b\rceil$. We construct $2n$ prefix goods in $K$ batches, each containing $b$ goods except possibly the last. Set $w_K=1$ and define the remaining weights backwards by
\[
w_t=\prod_{s=t+1}^{K}(1+w_s)
\qquad(t=K-1,\ldots,1).
\]
Let
\[
\delta=\frac{1}{2\prod_{s=1}^{K}(1+w_s)}.
\]
Announce $3n$ goods, MMS $1$, and total value $n$ for every agent.

Let $u_{i,t}$ denote agent $i$'s utility at the beginning of batch $t$, with $u_{i,1}=0$, and write $u_i=u_{i,K+1}$ for her utility at the end of the prefix. Each good in batch $t$ is worth $w_t(\delta+u_{i,t})$ to her until she receives her first good in that batch, including that first receipt. Every subsequent good in the same batch is worth zero to her.

If agent $i$ receives any good in batch $t$, her utility increases by exactly $w_t(\delta+u_{i,t})$. Therefore,
\begin{equation}\label{eq:population-gain}
\delta+u_{i,t+1}
=
\delta+u_{i,t}+w_t(\delta+u_{i,t})
=
(1+w_t)(\delta+u_{i,t}).
\end{equation}
Otherwise, her utility remains unchanged. Thus each batch either leaves $\delta$ plus her accumulated utility unchanged or multiplies it by $1+w_t$. Starting from $u_{i,1}=0$, we obtain
\begin{equation}\label{eq:population-prefix-cap}
\delta+u_{i,t}
\le \delta\prod_{s=1}^{t-1}(1+w_s),
\qquad
u_i
\le \delta\prod_{s=1}^{K}(1+w_s)-\delta
=\frac12-\delta.
\end{equation}
For a good $g$ in batch $t$ with $v_i(g)>0$, it follows that
\[
v_i(g)
=
w_t(\delta+u_{i,t})
\le
\delta w_t\prod_{s=1}^{t-1}(1+w_s)
<
\delta\prod_{s=1}^{K}(1+w_s)
=
\frac12.
\]
Hence every prefix good is worth less than $1/2$ to every agent.

If agent $i$ receives no good in batch $t$, every good in that batch is worth at least $u_i+\delta$ to her. Indeed, her utility at the end of that batch is still $u_{i,t}$. In each later batch, \eqref{eq:population-gain} applies if she receives a good, and her utility remains unchanged otherwise. Consequently, for every good $g$ in batch $t$,
\begin{equation}\label{eq:population-missed}
\delta+u_i
\le
(\delta+u_{i,t})\prod_{s=t+1}^{K}(1+w_s)
=
w_t(\delta+u_{i,t})
=
v_i(g).
\end{equation}

After the prefix, for each agent $i$, partition the $2n$ prefix goods into $n$ pairs, each containing one of the $n$ goods most valuable to $i$ and one of the remaining $n$ goods. Denote these pairs by $P_{i,1},\ldots,P_{i,n}$. Append $n$ completion goods $h_1,\ldots,h_n$, with
\[
v_i(h_j)=1-v_i(P_{i,j})
\qquad(i,j\in[n]).
\]
These values are nonnegative because every pair is worth less than $1$. For each agent $i$, the bundles $P_{i,j}\cup\{h_j\}$, $j\in[n]$, partition all goods and each have value exactly $1$. Her total value is therefore $n$, and her MMS is exactly $1$. The instance contains $3n$ goods, as announced.

If agent $i$ receives at most $n/b$ prefix goods, she receives goods in at most $n/b$ batches. Since each batch contains at most $b$ goods, these batches together contain at most $n$ goods. At least $n$ of the $2n$ prefix goods therefore belong to batches in which she receives no good. By \eqref{eq:population-missed}, each of these goods is worth at least $u_i+\delta$ to her. Every pair $P_{i,j}$ contains one of her $n$ most valuable prefix goods and hence has value at least $u_i+\delta$. Receiving exactly one completion good consequently leaves her with utility at most $u_i+1-(u_i+\delta)=1-\delta$.

Now suppose that $p$ agents finish with utility strictly greater than $1-\delta$. By \eqref{eq:population-prefix-cap}, each needs a completion good. If $r$ of these $p$ agents receive exactly one completion good, the remaining $p-r$ agents receive at least two. Since there are only $n$ completion goods, $r+2(p-r)\le n$, so $r\ge2p-n$. By the preceding paragraph, each of these $r$ agents must have received more than $n/b$ prefix goods. Together, they must therefore have received more than
\[
(2p-n)\frac{n}{b}
\ge
2\left(p-\left\lceil\frac n2\right\rceil\right)\frac{n}{b}
=
2n
\]
prefix goods, where the equality uses the definition of $b$. This contradicts the prefix length.

Each arriving value vector depends only on earlier allocation decisions, and the completion is determined after the prefix. For the fixed deterministic algorithm, the construction therefore gives a finite input satisfying every announcement. Since $\delta>0$ depends only on $n$ and $p$, we obtain $A(n,p)\le1-\delta<1$.

Finally, fix $\varepsilon\in(0,1/2]$. If $p\ge(1/2+\varepsilon)n$, then $b\ge\varepsilon n-1/2\ge\varepsilon n/2$ for all sufficiently large $n$. Hence $K\le\lceil4/\varepsilon\rceil$. The weights and hence $\delta$ depend only on $K$, so the minimum of these positive values of $\delta$ over $1\le K\le\lceil4/\varepsilon\rceil$ gives a constant $\Delta_\varepsilon>0$, independent of $n$, such that $A(n,p)\le1-\Delta_\varepsilon$.
\end{proof}

\subsection{Comparison of the Bounds}\label{sec:pop-comparison}

Let $U_{n,p}=\min\{1,1/D_{n,p}\}$. Theorems~\ref{r:4.1} and~\ref{r:4.2} place both optimal approximation ratios between $a_{n,p}$ and $U_{n,p}$. We first give a uniform comparison of these bounds and determine their exact worst-case ratio.

\Needspace{11\baselineskip}
\begin{theorem}[Uniform comparison of the bounds]\label{r:4.4}
Let $z_\star>0$ be the unique solution of
\[
\log\left(e^{z_\star}+\frac{e^{z_\star}-1}{z_\star}\right)=1,
\]
and set $\gamma=1+z_\star\approx1.399$. For every $n\ge2$ and $1\le p\le n$,
\[
a_{n,p}
\le A_{\mathrm{des}}(n,p)
\le A(n,p)
\le U_{n,p}
\le\gamma a_{n,p}.
\]
Moreover, $\sup_{n\ge2,\;1\le p\le n}U_{n,p}/a_{n,p}=\gamma$, and this supremum is approached when $q=\lfloor n/e\rfloor$ and $n\to\infty$.
\end{theorem}

We next describe how the guarantees depend on the required population. Besides the exact full-MMS threshold, the bounds characterize when a positive constant approximation ratio remains possible and when the optimal approximation ratio tends to zero.

\begin{corollary}[Population regimes]\label{r:4.5}
Both $A_{\mathrm{des}}(n,p)$ and $A(n,p)$ are $\Theta(1/(1+D_{n,p}))$. The following statements hold.

\begin{enumerate}
\item\label{it:population-full} $A_{\mathrm{des}}(n,p)=A(n,p)=1$ if and only if $p\le\lceil n/2\rceil$.
\item\label{it:population-constant} For any integer sequence $1\le p=p(n)\le n$, either optimal approximation ratio has a positive lower bound independent of $n$, valid for all sufficiently large $n$, if and only if $q=n-p=\Omega(n)$.
\item\label{it:population-one} Along any such sequence, either optimal approximation ratio tends to $1$ if and only if $(p-n/2)_+=o(n)$, where $x_+=\max\{x,0\}$.
\item\label{it:population-zero} Either optimal approximation ratio tends to zero if and only if $q=o(n)$. In this case,
\[
A_{\mathrm{des}}(n,p)
\sim A(n,p)
\sim\frac1{D_{n,p}}
\sim\frac1{\log(n/(q+1))}.
\]
\end{enumerate}
\end{corollary}

\begin{figure}[H]
\centering
\includegraphics[width=\linewidth]{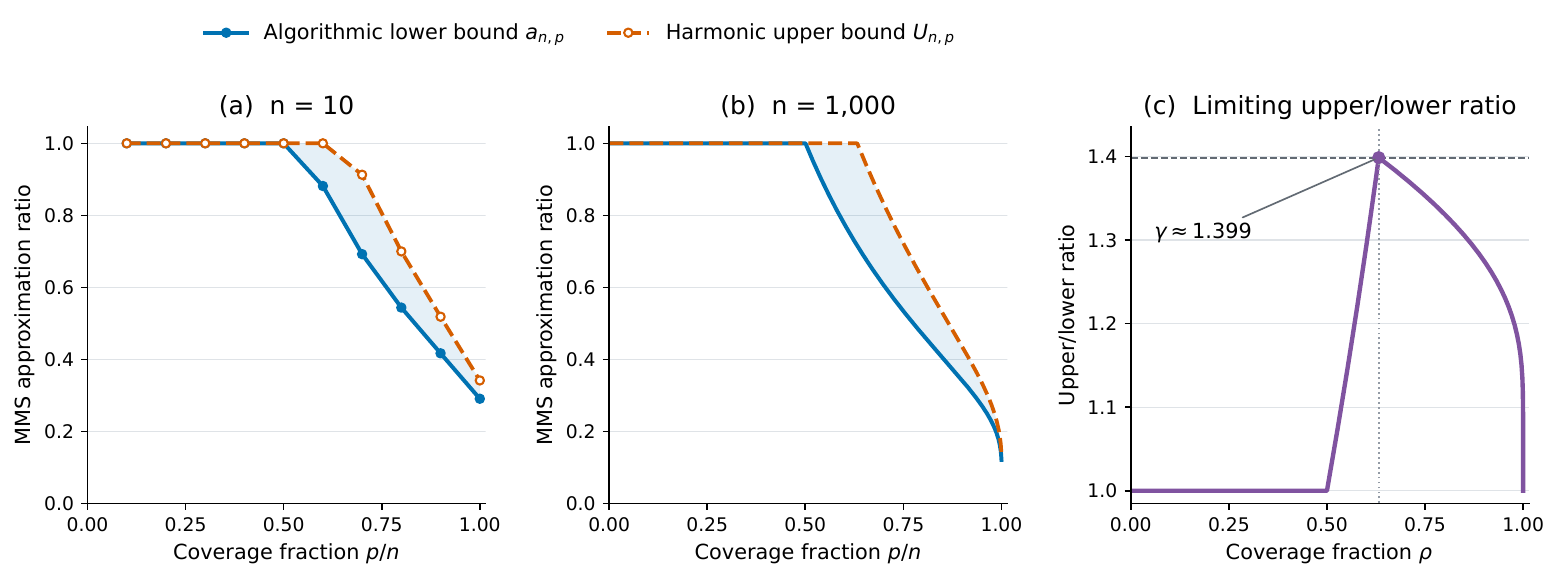}
\caption{Comparison of the algorithmic lower bound $a_{n,p}$ and the harmonic upper bound $U_{n,p}$. Panels (a) and (b) show the bounds for $n=10$ and $n=1000$, evaluated at integer values of $p$. Panel (c) shows their limiting ratio when $p/n\to\rho$. The maximum is $\gamma\approx1.399$, attained at $\rho=1-e^{-1}\approx0.6321$.}\label{fig:population-bounds}
\end{figure}

Figure~\ref{fig:population-bounds} shows that the algorithmic lower bound and the harmonic upper bound coincide up to the full-MMS threshold and become asymptotically equal again as $n\to\infty$ with $p/n\to1$. Their largest limiting ratio is $\gamma\approx1.399$, attained when $p/n\to1-1/e$ (Theorem~\ref{r:4.4}). For $q=\lfloor n/\log n\rfloor$, Corollary~\ref{r:4.5}(\ref{it:population-zero}) gives $A_{\mathrm{des}}(n,n-q)\sim A(n,n-q)\sim1/\log\log n$. Allowing this many agents to fall short improves the asymptotically optimal guarantee from $1/\log n$ to $1/\log\log n$, while still protecting a proportion $1-o(1)$ of the agents.

The proofs of Theorem~\ref{r:4.4} and Corollary~\ref{r:4.5} are given in Appendix~\ref{app:population}.

\section{Inexact MMS Information}\label{sec:inexact}

We now consider guarantees for all agents when the supplied MMS information is inexact. Neoh et al.~\cite{neoh2026} model inaccurate total-value information in online fair division through valid lower and upper bounds. Interval predictions also appear in online knapsack, where Daneshvaramoli et al.~\cite{daneshvaramoli2025} measure uncertainty by the ratio of the upper and lower endpoints. Here, the intervals contain the agents' MMS values, and we distinguish which endpoints are available to the algorithm.

For each agent $i$, let $[L_i,U_i]$ be a valid interval containing $\mu_i$. For a finite width bound $Q\ge1$, we require
\[
0\le L_i\le\mu_i\le U_i\le QL_i
\qquad(i\in N).
\]
For $L_i>0$, the width condition is equivalent to $U_i/L_i\le Q$. Under this promise, $\mu_i=0$ if and only if $L_i=U_i=0$. Such agents are identified by a supplied zero endpoint and satisfy their MMS requirements automatically. An instance with all intervals equal to $[0,0]$ has width $1$ by convention.

In the \emph{upper-estimate model}, the algorithm receives only $U_i$ for each agent. In the \emph{lower-estimate model}, it receives only $L_i$. In the \emph{known-interval model}, it receives both endpoints. The applicable model and all supplied endpoints are revealed before the first good arrives.

When only one endpoint is supplied, the other endpoint and the width bound are unavailable to the algorithm. We evaluate the same algorithm for every $Q\ge1$ on instances admitting valid intervals of width at most $Q$. Equivalently, the possible shares satisfy $U_i/Q\le\mu_i\le U_i$ in the upper-estimate model and $L_i\le\mu_i\le QL_i$ in the lower-estimate model. In learning-augmented terms, these are one-sided predictions with an unknown error bound. When both endpoints are supplied, the algorithm can compute the largest ratio $U_i/L_i$ over positive lower endpoints and use it to choose its parameters.

For each information model, we measure an algorithm's performance by its worst-case MMS approximation ratio. For a deterministic algorithm $\mathcal A$ and a width bound $Q\ge1$, define
\[
F_{\mathcal A,n}(Q)
=
\inf_{\substack{I,\ i\in N\\ \mu_i>0}}
\frac{v_i(A_i)}{\mu_i},
\]
where $I$ ranges over all finite instances of width at most $Q$ in the specified information model, and $A$ is the allocation returned by $\mathcal A$. Instances with no positive MMS impose no constraint. Thus, $F_{\mathcal A,n}(Q)$ is the largest approximation ratio that $\mathcal A$ guarantees to every agent on every such instance.

Table~\ref{tab:inexact} summarizes the available information and the resulting guarantees. For each fixed $n$, supplying an upper endpoint in addition to a valid lower estimate improves the optimal dependence on $Q$ from $Q^{-1}$ to $Q^{-1/2}$.

\begin{table}[H]
\centering
\begin{tabularx}{\linewidth}{@{}>{\raggedright\arraybackslash}p{.19\linewidth}>{\raggedright\arraybackslash}p{.21\linewidth}>{\raggedright\arraybackslash}p{.17\linewidth}>{\raggedright\arraybackslash}X@{}}
\toprule
Model & Information supplied before arrival & Instance width known in advance? & Main conclusion \\
\midrule
Upper estimates (\S\ref{sec:upper-est}) & $U_i$ only & No & No guarantee positive at every finite $Q$ \\
Lower estimates (\S\ref{sec:lower-est}) & $L_i$ only & No & $\displaystyle\frac{1+o(1)}{Q\log n}$ \\
Known intervals (\S\ref{sec:known-intervals}) & Both $L_i$ and $U_i$ & Yes & $\Theta_n(1/\sqrt Q)$ \\
\bottomrule
\end{tabularx}
\caption{MMS guarantees under different information models. For lower estimates, the guarantee is $\frac{1+o(1)}{\log n}\cdot\frac1Q$, where $o(1)$ depends only on $n$ and tends to zero as $n\to\infty$. The known-interval entry is optimal up to factors depending only on $n$, as $Q\to\infty$.}\label{tab:inexact}
\end{table}

\subsection{Upper Estimates}\label{sec:upper-est}

\begin{theorem}[Impossibility with upper estimates]\label{r:5.1}
For every $n\ge2$ and every deterministic algorithm $\mathcal A$ in the upper-estimate model, there exists a finite $Q\ge1$ such that $F_{\mathcal A,n}(Q)=0$.
\end{theorem}
\begin{proof} Fix a deterministic algorithm $\mathcal A$ and suppose, for a contradiction, that $g(Q):=F_{\mathcal A,n}(Q)>0$ for every finite $Q\ge1$.

If $U_i=0$, then $\mu_i=0$ and agent $i$ satisfies the guarantee automatically. In the construction below, we supply the upper estimate $U_i=1$ to every agent.

Choose $0<h<\min\{g(1),1\}$, and then choose
\[
0<\delta<\min\{h/2,\;h\,g(1/h)\}.
\]

We first describe how to embed a two-agent construction into an instance with $n$ agents. Present $n-2$ goods worth $1$ to every agent. At most $n-2$ agents receive any of these goods, so we can select two agents who receive none and call them the \emph{core agents}. All subsequent core goods are worth zero to every noncore agent. After the core construction ends, append two final goods worth $1$ to every noncore agent and $0$ to both core agents.

Each noncore agent has exactly $n$ positive-value goods, all worth $1$, and therefore has MMS $1$. For a core agent, suppose that her two-agent MMS on the core goods is $\sigma\le1$. Her $n$-agent MMS in the full instance is then exactly $\sigma$. Indeed, placing each initial good in a separate bundle and partitioning the core goods into two bundles of value at least $\sigma$ gives an $n$-bundle partition witnessing an MMS of at least $\sigma$. Conversely, every $n$-bundle partition has at least two bundles containing no initial good. If both had value greater than $\sigma$, their core goods could be extended to a partition of all core goods into two bundles, each worth more than $\sigma$, contradicting the definition of $\sigma$. The final goods have zero value to the core agents and do not affect this argument.

Now present a first core good $h_1$ worth $\delta$ to both core agents. If it is assigned to a noncore agent, present one more core good worth $\delta$ to both core agents and end the core construction. Both core agents then have MMS $\delta$, and at least one receives zero utility. The final goods add no value to either core agent, so this branch contradicts $g(1/\delta)>0$.

Otherwise, call the recipient of $h_1$ agent $a$, and call the other core agent $b$. The remaining core goods have the values shown below, subject to the stopping rules that follow.

\begin{center}
\begin{tabular}{@{}lcccc@{}}
\toprule
Agent & $h_1$ & $h_2$ & $h_3$ & $h_4$ \\
\midrule
$a$ & $\delta$ & $1$ & $h-\delta$ & $1-h$ \\
$b$ & $\delta$ & $h-\delta$ & $1$ & $1-h$ \\
\bottomrule
\end{tabular}
\end{center}

At any early stopping branch, omit the remaining core goods and append the two final goods.

If $h_2$ is not assigned to $b$, end the core construction after $h_2$. Since $1>\delta$ and $h-\delta>\delta$, both core agents have two-agent MMS $\delta$ on these two goods, and hence MMS $\delta$ in the full instance. Agent $b$ receives zero utility. This contradicts $g(1/\delta)>0$, so $h_2$ must be assigned to $b$.

If $h_3$ is not assigned to $a$, end the core construction after $h_3$. In each core row, the value-$1$ good forms one bundle, while the other two goods form a bundle of value $h$. Conversely, every partition into two bundles has a bundle avoiding the value-$1$ good, whose value is at most $h$. Both core agents therefore have two-agent MMS $h$, and hence MMS $h$ in the full instance. Agent $a$ receives only $\delta$, so
\[
\frac{v_a(A_a)}{\mu_a}
=
\frac{\delta}{h}
<
g(1/h),
\]
again a contradiction. Thus $h_3$ must be assigned to $a$.

Now present $h_4$. In each core row, the value-$1$ good forms one bundle, while the remaining goods have total value $\delta+(h-\delta)+(1-h)=1$. The total core value is $2$, so both core agents have two-agent MMS exactly $1$, and hence MMS $1$ in the full instance. The noncore agents also have MMS $1$, so all upper estimates are exact. Before $h_4$, agents $a$ and $b$ have utilities $h$ and $h-\delta$, respectively. At least one of them does not receive $h_4$, and the two final goods have zero value to both. That agent therefore finishes with utility at most $h<g(1)$, contradicting the guarantee for exact information.

Every branch is a finite instance with positive MMS values satisfying the supplied upper estimates. Each arriving value vector depends only on earlier allocations, so fixing the deterministic algorithm determines a finite input sequence. The contradiction proves the theorem.
\end{proof}

\subsection{Lower Estimates}\label{sec:lower-est}

\begin{theorem}[Upper bound with lower estimates]\label{r:5.2}
Fix $n\ge2$ and a deterministic algorithm $\mathcal A$ in the lower-estimate model. Then $F_{\mathcal A,n}(Q)=O(1/Q)$ as $Q\to\infty$.
\end{theorem}
\begin{proof} If $F_{\mathcal A,n}(Q)\le1/Q$ for every $Q\ge2$, the conclusion follows immediately. Otherwise, fix $Q_0\ge2$ such that
\[
F_{\mathcal A,n}(Q_0)>\frac1{Q_0}.
\]
Fix an arbitrary $Q\ge Q_0+1$. We construct an instance of width at most $Q$ on which some agent's MMS approximation ratio is at most $Q_0/Q$. Supply $L_i=1$ for every agent.

Use the embedding from the proof of Theorem~\ref{r:5.1}, with the initial common value changed from $1$ to $Q$. Specifically, present $n-2$ goods worth $Q$ to every agent and select two agents who receive none as the core agents. All core goods are worth zero to the noncore agents. After the core construction ends, append two final goods worth $1$ to every noncore agent and $0$ to both core agents.

Each noncore agent has exactly $n$ positive-value goods: $n-2$ goods worth $Q$ and two goods worth $1$. Placing one positive good in each bundle gives MMS at least $1$. Any partition with positive minimum must place exactly one positive good in each bundle, so its minimum is at most $1$. Hence every noncore agent has MMS exactly $1$.

For a core agent whose two-agent MMS on the core goods is $\sigma\le Q$, the partition argument in Theorem~\ref{r:5.1} gives an $n$-agent MMS of exactly $\sigma$. Indeed, placing each initial good in a separate bundle and using an optimal two-bundle partition of the core goods gives MMS at least $\sigma$. Conversely, every $n$-bundle partition has at least two bundles containing no initial good. Their core goods can be extended to a two-bundle partition of all core goods, so the minimum of the original partition is at most $\sigma$.

Present a first core good $h_1$ worth $1$ to both core agents. If it is assigned to a noncore agent, present a second core good worth $1$ to both core agents and end the core construction. Both core agents have MMS $1$, and at least one receives zero utility. All lower estimates are exact on this branch, contradicting $F_{\mathcal A,n}(Q_0)>0$.

Otherwise, call the recipient of $h_1$ agent $a$, and call the other core agent $b$. Continue according to the following table, subject to the stopping rules below.

\begin{center}
\begin{tabular}{@{}lcccc@{}}
\toprule
Agent & $h_1$ & $h_2$ & $h_3$ & $h_4$ \\
\midrule
$a$ & $1$ & $Q-1$ & $Q_0-1$ & $Q-1$ \\
$b$ & $1$ & $1$ & $Q-1$ & $Q-1$ \\
\bottomrule
\end{tabular}
\end{center}

At any early stopping branch, omit the remaining core goods and append the two final goods.

If $h_2$ is not assigned to $b$, end the core construction after $h_2$. Both core agents have MMS $1$, but $b$ receives zero utility. This again contradicts $F_{\mathcal A,n}(Q_0)>0$, so $h_2$ must be assigned to $b$.

If $h_3$ is not assigned to $a$, end the core construction after $h_3$. Agent $a$'s two-agent MMS on the core goods is $Q_0$: the partition $\{h_2\},\{h_1,h_3\}$ has values $Q-1$ and $Q_0$, with $Q-1\ge Q_0$, while every partition has a bundle avoiding $h_2$, whose value is at most $Q_0$. Agent $b$'s two-agent MMS is $2$: the partition $\{h_3\},\{h_1,h_2\}$ has values $Q-1$ and $2$, with $Q-1\ge Q_0\ge2$, and every partition has a bundle avoiding $h_3$, whose value is at most $2$. These are also their MMS values in the full instance.

The noncore agents have MMS $1$, so the instance has width at most $Q_0$. Agent $a$ receives only $1$, giving
\[
\frac{v_a(A_a)}{\mu_a}
=
\frac1{Q_0}
<
F_{\mathcal A,n}(Q_0),
\]
a contradiction. Thus $h_3$ must be assigned to $a$.

Now present $h_4$. Both core agents have two-agent MMS $Q$. For $b$, pairing each value-$(Q-1)$ good with a value-$1$ good gives two bundles worth $Q$, and her total core value is $2Q$. For $a$, pairing the two value-$(Q-1)$ goods separately with the two smaller goods gives bundle values $Q$ and $Q+Q_0-2$, both at least $Q$. Conversely, if the two value-$(Q-1)$ goods lie in one bundle, the other bundle has value at most $Q_0\le Q-1$. If they lie in different bundles, at least one bundle receives additional value at most $1$ from the two smaller goods. Her two-agent MMS is therefore at most $Q$.

By the embedding, both core agents have MMS $Q$ in the full instance. Before $h_4$, their utilities are $Q_0$ and $1$, respectively. At least one does not receive $h_4$, and the final goods have zero value to both. That agent finishes with utility at most $Q_0$, proving
\[
F_{\mathcal A,n}(Q)\le\frac{Q_0}{Q}.
\]

Every branch satisfies the supplied lower estimates, and each arriving value vector depends only on earlier allocations. The construction therefore yields a finite valid input for the fixed deterministic algorithm. It is essential here that the algorithm sees the same lower estimates on the continuations evaluated at $Q_0$ and at $Q$.

Since $Q\ge Q_0+1$ was arbitrary, the bound holds throughout this range. Here $Q_0$ depends only on the fixed algorithm and $n$, establishing the claimed asymptotic upper bound.
\end{proof}

Applying Algorithm~\ref{alg:wpt} to values scaled by the supplied lower estimates attains the inverse-linear rate with the coefficient $a_n$ defined in~\eqref{eq:wpt-weights}.

\begin{theorem}[Guarantee from lower estimates]\label{r:5.3}
Using only the lower estimates, Algorithm~\ref{alg:wpt} can be implemented to guarantee $v_i(A_i)\ge a_nL_i$ for every agent. Consequently, it guarantees an MMS approximation ratio of $a_n/Q$ for every agent and every $Q\ge1$.
\end{theorem}
\begin{proof} Let $P=\{i:L_i>0\}$ and $k=|P|$. Under the finite-width promise, $L_i=0$ implies $\mu_i=0$, so agents outside $P$ satisfy their MMS requirements automatically. If $k=0$, assign all goods to agent~$1$. If $k=1$, give every good to the unique agent $i\in P$. Her utility is then at least $\mu_i\ge L_i\ge a_nL_i$.

Suppose $k\ge2$. Relabel the agents in $P$ in their original relative order and run Algorithm~\ref{alg:wpt} on the values $v_i(g)/L_i$, with threshold $a_k$ and weights $w_i=(1+iz_k)^{-1}$ for $i\in[k]$. The $n$-agent MMS of each of these $k$ agents in the scaled instance is $\mu_i/L_i\ge1$. The weights sum to $1$, and
\[
\frac{a_k}{w_i}+(i-1)a_k=i\le n-k+i.
\]
Lemma~\ref{r:3.2} with $p=k$ therefore guarantees value at least $a_k$ to every selected agent in the scaled units. Restoring the original units gives
\[
v_i(A_i)\ge a_kL_i\ge a_nL_i\ge\frac{a_n}{Q}\mu_i,
\]
where the second inequality uses the monotonicity of $a_n$ and the last uses $\mu_i\le QL_i$. The same algorithm works for every $Q$, because its decisions use only the lower estimates and the arriving values.
\end{proof}

Theorem~\ref{r:5.3} provides the coefficient $a_n$ for a $1/Q$ guarantee valid for all $Q\ge1$. Conversely, at $Q=1$, every lower estimate equals the corresponding MMS, so Theorem~\ref{r:3.3} gives $F_{\mathcal A,n}(1)\le1/H_n$ for every deterministic algorithm $\mathcal A$ in the lower-estimate model. Hence
\[
a_n
\le \sup_{\mathcal A}\inf_{Q\ge1}QF_{\mathcal A,n}(Q)
\le \frac{1}{H_n}.
\]
Since $a_n$ and $1/H_n$ are both asymptotic to $1/\log n$, the optimal uniform coefficient is $(1+o(1))/\log n$, where $o(1)$ depends only on $n$.

\subsection{Known Intervals}\label{sec:known-intervals}

In the known-interval model, let $R_n(Q)=\sup_{\mathcal A}F_{\mathcal A,n}(Q)$, where the supremum ranges over deterministic algorithms that receive both endpoints. The optimization is performed separately for each $Q$, and an algorithm may use the width computed from its supplied intervals to choose its parameters. In Sections~\ref{sec:upper-est} and~\ref{sec:lower-est}, a single fixed algorithm is instead evaluated across all widths without receiving a width bound.

\begin{theorem}[Upper bound with known intervals]\label{r:5.4}
For $k\ge1$, let $S(k)=\sum_{t=1}^{k}\lfloor k/t\rfloor$. For every $n\ge2$ and $Q\ge1$,
\[
R_n(Q)\le \min\left\{\frac1{H_n},\,C_n(Q)\right\},
\]
where
\[
C_n(Q)=
\begin{cases}
\displaystyle \frac1Q,
&1\le Q\le S(n-1)+1,\\[6pt]
\displaystyle \frac{2}{1+\sqrt{1+4QS(n-1)}},
&Q>S(n-1)+1.
\end{cases}
\]
\end{theorem}
\begin{proof} Fix $Q\ge1$ and any deterministic known-interval algorithm, and supply the interval $[1,Q]$ to every agent. Apply Lemma~\ref{r:3.4} with $q=0$ to these allocation decisions. For every $\alpha>1/H_n$, the lemma gives a finite instance in which every agent has MMS $1$, but some agent receives value less than $\alpha$. The supplied intervals are therefore valid. Since the algorithm and $\alpha>1/H_n$ were arbitrary, $R_n(Q)\le1/H_n$.

For the width-dependent bound, fix a deterministic algorithm, put $k=n-1$, and choose a parameter $x\in[1,Q]$, to be specified below. Supply the interval $[1,Q]$ to every agent, and define
\[
d_t=\frac{\lfloor k/t\rfloor}{S(k)}
\qquad(t\in[k]).
\]
These values are positive and nonincreasing, and $\sum_{t=1}^{k}d_t=1$.

First present $k$ goods worth $x$ to every agent. If some agent receives more than one of them, at least two agents remain empty. Present one good worth $1$ to everyone and terminate. Every agent then has exactly $n$ positive-value goods, whose minimum value is $1$, so every MMS equals $1$. At least one agent remains empty.

We may therefore assume that the initial goods go to distinct agents. Let $e$ be the unique empty agent. Present up to $k$ intermediate goods, where intermediate good $t$ is worth $d_t$ to $e$ and $Q$ to every other agent.

If $e$ receives none of these goods, terminate after the $k$-th intermediate good. Placing the $k$ initial goods in separate bundles and all intermediate goods in the remaining bundle gives every agent an MMS of at least $1$. There are $2n-2$ goods, each worth at most $Q$, so every partition into $n$ bundles contains a bundle with at most one good. Hence every MMS is at most $Q$, and the announced intervals are valid. Agent $e$ receives zero utility.

Otherwise, suppose that $e$ first receives intermediate good $t$. Append $n-t$ goods worth $Q$ to everyone and terminate. The instance contains $k+t+(n-t)=2n-1$ goods, so the same counting argument gives an MMS of at most $Q$ for every agent. Indeed, every partition into $n$ bundles contains a bundle with at most one good, and every singleton value is at most $Q$.

For each $j\ne e$, the $t$ intermediate goods and the $n-t$ final goods provide $n$ goods worth $Q$, so $\mu_j=Q$. For agent $e$, place the $n-t$ final goods in separate bundles. Divide the $k$ initial goods among the remaining $t$ bundles, with at least $\lfloor k/t\rfloor$ initial goods in each, and place one intermediate good in each of these bundles. Every intermediate good presented so far is worth at least $d_t$ to $e$. Therefore
\[
\mu_e
\ge
\min\left\{
Q,\,
\left\lfloor\frac{k}{t}\right\rfloor x+d_t
\right\}
\ge1.
\]

The first $t-1$ intermediate goods and the $n-t$ final goods together number $n-1$, so some agent receives none of them. If this agent is $j\ne e$, she receives only her initial good and has ratio $x/Q$. If this agent is $e$, she receives only intermediate good $t$, and her ratio is at most
\[
\begin{aligned}
\frac{d_t}
{\min\{Q,\lfloor k/t\rfloor x+d_t\}}
&=
\max\left\{
\frac{d_t}{Q},
\frac{d_t}{\lfloor k/t\rfloor x+d_t}
\right\}\\
&=
\max\left\{
\frac{d_t}{Q},
\frac1{1+xS(k)}
\right\}\\
&\le
\max\left\{
\frac{x}{Q},
\frac1{1+xS(k)}
\right\},
\end{aligned}
\]
where the last inequality uses $d_t\le1\le x$. Since the construction applies to every deterministic algorithm,
\[
R_n(Q)
\le
\max\left\{
\frac{x}{Q},
\frac1{1+xS(k)}
\right\}
\qquad\text{for every }x\in[1,Q].
\]

If $Q\le S(k)+1$, choose $x=1$, obtaining $R_n(Q)\le1/Q$. If $Q>S(k)+1$, choose the positive solution of $x(1+xS(k))=Q$. This solution belongs to $[1,Q]$, and the two terms agree:
\[
\frac{x}{Q}
=
\frac1{1+xS(k)}
=
\frac{2}{1+\sqrt{1+4QS(k)}}.
\]
The two expressions coincide at $Q=S(k)+1$. This proves the stated bound.
\end{proof}

Theorem~\ref{r:5.3} gives an $a_n/Q$ guarantee by scaling values with the lower endpoints. The following proposition shows that allowing the threshold, weights, and scales to depend on the supplied intervals still cannot improve the inverse-linear dependence on $Q$.

\begin{proposition}[Limits of Algorithm~\ref{alg:wpt}]\label{r:5.5}
Consider any deterministic policy $\mathcal A$ that, before the first arrival, chooses a threshold $a\in(0,1]$, positive weights $w_1,\ldots,w_n$, and positive scales $\lambda_1,\ldots,\lambda_n$ using the supplied intervals. It then runs Algorithm~\ref{alg:wpt} on all $n$ agents with values $v_i(g)/\lambda_i$, keeping these parameters fixed throughout the allocation. The scales need not belong to their respective intervals. Then $F_{\mathcal A,n}(Q)\le1/Q$ for every $n\ge2$ and $Q\ge1$.
\end{proposition}
\begin{proof} For $Q=1$, the conclusion follows from $F_{\mathcal A,n}(1)\le1$. Suppose $Q>1$, and supply the interval $[1,Q]$ to every agent. These intervals determine all parameters chosen by $\mathcal A$. Write
\[
t_i=a\lambda_i,
\qquad
r_i=\frac{\lambda_i}{w_i}.
\]
Agent $i$ becomes inactive when her utility in the original units reaches $t_i$, and the weighted rule compares scores $w_iv_i(g)/\lambda_i=v_i(g)/r_i$.

\textbf{Case 1: $t_i\le1$ for some agent $i$.} Present a good worth $t_i$ only to $i$. She is the unique agent eligible for the large-good priority rule, so she receives it and immediately becomes inactive. Next present $n-1$ goods worth $Q$ and one good worth $Q-t_i$, all valued only by $i$. The other agents remain active with zero utility, so $i$ receives none of these goods. Finally, present $n$ goods worth $1$ to every other agent and $0$ to $i$.

For agent $i$, pair the first good with the good worth $Q-t_i$, and place each of the $n-1$ value-$Q$ goods in a separate bundle. These bundles all have value $Q$, and her total value is $nQ$, so $\mu_i=Q$. Each other agent has exactly $n$ positive-value goods, all worth $1$, and therefore has MMS $1$. Thus all supplied intervals are valid. Agent $i$ finishes with utility $t_i$, giving $v_i(A_i)/\mu_i=t_i/Q\le1/Q$.

\textbf{Case 2: $t_j>1$ for every agent $j$.} Choose an agent $i$ maximizing $r_i$, and take $\varepsilon>0$ such that $1+\varepsilon<\min\{Q,t_1,\ldots,t_n\}$.

Present $n$ goods $g_1,\ldots,g_n$ with identical value vectors:
\[
v_i(g_\ell)=1,
\qquad
v_j(g_\ell)=(1+\varepsilon)\frac{r_j}{r_i}
\quad(j\ne i).
\]
Since $r_j\le r_i$, every singleton value is below the corresponding threshold, so the large-good priority rule never applies to these goods. Moreover, every other agent has a strictly larger weighted score than $i$:
\[
\frac{v_j(g_\ell)}{r_j}
=\frac{1+\varepsilon}{r_i}
>
\frac1{r_i}
=\frac{v_i(g_\ell)}{r_i}.
\]
Thus $i$ cannot receive a prefix good while another agent remains active.

Each other agent must receive at least two prefix goods before becoming inactive, because one such good is worth less than her threshold. Making all $n-1$ other agents inactive therefore requires at least $2(n-1)\ge n$ goods. Before any of the $n$ prefix goods arrives, at most $n-1$ goods have been allocated. Hence another agent remains active at every prefix arrival, and $i$ receives none of these goods.

Append $n$ goods $h_1,\ldots,h_n$, with values
\[
v_i(h_\ell)=0,
\qquad
v_j(h_\ell)
=Q-(1+\varepsilon)\frac{r_j}{r_i}
\quad(j\ne i).
\]
These values are nonnegative because $r_j\le r_i$ and $1+\varepsilon<Q$. Each pair $\{g_\ell,h_\ell\}$ is worth $1$ to $i$ and $Q$ to every other agent. The resulting $n$ pairs, together with the corresponding total values $n$ and $nQ$, show that $\mu_i=1$ and $\mu_j=Q$ for every $j\ne i$. All supplied intervals are valid, but $i$ receives zero utility from both the prefix and the appended goods. This proves the bound.
\end{proof}

Algorithm~\ref{alg:two-threshold} uses a basic threshold $b$ and a final threshold $T=\sqrt Q\,b$. Reaching $b$ changes an agent's priority, while reaching $T$ makes her inactive. This allows agents to continue receiving goods after reaching the basic threshold, subject to a value comparison that protects agents still below it.

When at least one lower endpoint is positive, set $Q_i=U_i/L_i$ for each agent with $L_i>0$ and let $Q=\max_{i:L_i>0}Q_i$. For each such agent $i$, use $L_i$ as her unit of value. Her MMS in these units is $\mu_i/L_i\in[1,Q_i]$. In the algorithm and its analysis, $v_i$ and $\mu_i$ denote her valuation and MMS in these units. Using the total number $n$ of agents, set
\[
b=\frac{\sqrt Q}{1+3(n-1)\sqrt Q},
\qquad
T=\sqrt Q\,b.
\]
For an agent with $L_i>0$, let $u_i$ denote her accumulated utility in the normalized units. She is pending while $u_i<b$, active while $b\le u_i<T$, and inactive once $u_i\ge T$. An agent's state when a good arrives refers to her state before its allocation.

The allocation rules give priority to pending agents for goods worth at least $b$ to them and multiply their values by $\sqrt Q$ in the score comparison. Consequently, an active agent can receive a good while another agent remains pending only when her value exceeds $\sqrt Q$ times that pending agent's value.

The queue $\mathcal L$ records the order in which agents first reach $b$. Agents join at the back, and Rule 2 selects the first active agent in the queue who values the good at least $T$. This ordering protects agents who have already yielded priority to pending agents. An active agent $i$ may lose a good worth at least $T$ to her when it is assigned to a pending agent $j$. Giving priority to the agent who reached $b$ earlier prevents $j$, once active, from taking another such good while $i$ remains active.

\begin{algorithm}[H]
\caption{Two-Threshold Allocation}\label{alg:two-threshold}
\begin{algorithmic}[1]
\Require Valid intervals $[L_i,U_i]$ for all $i\in N$.
\Statex Break any remaining tie by smallest index.
\If{$L_i=0$ for every agent}
  \State Assign every arriving good to agent $1$ and stop.
\EndIf
\For{each $i$ with $L_i>0$}
  \State Set $Q_i\gets U_i/L_i$ and use $L_i$ as the unit of value.
\EndFor
\State $Q\gets\max_{i:L_i>0}Q_i$
\State $b\gets\sqrt Q/(1+3(n-1)\sqrt Q)$,\quad $T\gets\sqrt Q\,b$
\State Set $u_i\gets0$ for every $i$, and initialize the empty queue $\mathcal L$.
\For{each arriving good $g$}
  \State $P\gets\{i:L_i>0,\ u_i<b\}$\linelabel{step:interval:pending}
  \State $S\gets\{i:L_i>0,\ b\le u_i<T\}$\linelabel{step:interval:active}
  \If{$P\cup S=\varnothing$}\linelabel{step:interval:fallback}\Comment{Fallback}
    \State $j\gets1$\linelabel{step:interval:fallback-recipient}
  \ElsIf{some $i\in P$ has $v_i(g)\ge b$}\linelabel{step:interval:pending-test}\Comment{Rule 1}
    \State Choose $j\in P$ maximizing $v_j(g)$.\linelabel{step:interval:pending-pick}
  \ElsIf{some $i\in S$ has $v_i(g)\ge T$}\linelabel{step:interval:queue-test}\Comment{Rule 2}
    \State Choose the first such $j$ in $\mathcal L$.\linelabel{step:interval:queue-pick}
  \Else\linelabel{step:interval:score-rule}\Comment{Rule 3}
    \State Give $i\in P$ score $\sqrt Q\,v_i(g)$ and $i\in S$ score $v_i(g)$.\linelabel{step:interval:scores}
    \State Choose $j$ with maximum score, favoring pending agents in ties.\linelabel{step:interval:score-pick}
  \EndIf
  \State Assign $g$ to $j$ and set $u_j\gets u_j+v_j(g)$.
  \If{$j\in P$ and $u_j\ge b$}
    \State Append $j$ to $\mathcal L$.
  \EndIf
\EndFor
\end{algorithmic}
\end{algorithm}

\needspace{7\baselineskip}

\begin{lemma}[Remaining-value bounds]\label{r:5.6}
For every agent $i$ with $L_i>0$ and final utility $u_i<T$, Algorithm~\ref{alg:two-threshold} satisfies
\[
\mu_i\le
\begin{cases}
u_i+3(n-1)b,&u_i<b,\\
u_i+3(n-1)T,&b\le u_i<T.
\end{cases}
\]
\end{lemma}
\begin{proof} Fix such an agent $i$. She never becomes inactive, so the fallback in lines~\ref{step:interval:fallback}--\ref{step:interval:fallback-recipient} is never used. Every good is therefore assigned to a pending or active agent, and an inactive agent receives no further goods.

For each agent $j$ with $L_j>0$, let $B_j$ denote the good that first brings her utility to at least $b$, and let $D_j$ denote the good that first brings it to at least $T$, whenever these goods exist. These two goods may coincide.

\textbf{Case 1: $u_i<b$.} Agent $i$ remains pending throughout the allocation. For every other agent $j$ who reaches $b$, delete $B_j$, her last receipt as a pending agent. No good is deleted from an agent who never reaches $b$. Consider the goods received by $j$ while pending, excluding $B_j$ when it exists. Agent $j$ is selected either in line~\ref{step:interval:pending-pick} or in line~\ref{step:interval:score-pick}. Both choices maximize value among pending agents, since their scores in line~\ref{step:interval:scores} have the same multiplier. Hence $v_i(g)\le v_j(g)$. These receipts have total value less than $b$ to $j$, and therefore also to $i$.

Whenever an active agent $j$ receives a good $g$, the condition in line~\ref{step:interval:pending-test} is false, so every pending agent values it below $b$. If $j$ is selected in lines~\ref{step:interval:queue-test}--\ref{step:interval:queue-pick}, then $v_j(g)\ge T=\sqrt Q\,b>\sqrt Q\,v_i(g)$. If she is selected in lines~\ref{step:interval:score-rule}--\ref{step:interval:score-pick}, her score is $v_j(g)$, while $i$'s score is $\sqrt Q\,v_i(g)$. The preference for pending agents in line~\ref{step:interval:score-pick} makes the comparison strict, again giving $v_j(g)>\sqrt Q\,v_i(g)$.

Separate the last good that $j$ receives while active, if any. Before that receipt, her utility is below $T$, so all preceding active receipts together have value less than $T$ to $j$, and therefore less than $T/\sqrt Q=b$ to $i$. The last receipt itself is worth less than $b$ to $i$, whether or not it makes $j$ inactive. Thus, after deleting $B_j$, the three remaining contributions are pending receipts worth less than $b$, active receipts other than the last worth less than $T/\sqrt Q$, and the last active receipt worth less than $b$. Their total value to $i$ is less than $b+T/\sqrt Q+b=3b$.

After deleting precisely the existing goods $B_j$ for $j\ne i$, the remaining goods consist of $i$'s entire bundle and the receipts just bounded for the other agents. Their total value to $i$ is at most $u_i+3(n-1)b$. At most $n-1$ goods were deleted, so Lemma~\ref{lem:deletion} gives a remaining value of at least $\mu_i$, proving the first bound.

\textbf{Case 2: $b\le u_i<T$.} The good $B_i$ exists. For each other agent $j$ with $L_j>0$, choose the deletion according to the following rule.

\begin{center}
\begin{tabular}{@{}ll@{}}
\toprule
Order of reaching $b$ & Good deleted from $j$'s receipts \\
\midrule
$B_j$ precedes $B_i$ & $D_j$, if it exists \\
$B_i$ precedes $B_j$ & $B_j$ \\
$B_j$ does not exist & None \\
\bottomrule
\end{tabular}
\end{center}

The remaining goods in this case are those left after applying this table to every such $j$. If $B_j=D_j$, their common good is deleted in either applicable case. We bound the remaining receipts of $j$ in three groups.

First consider receipts strictly before $B_j$, or all receipts if $B_j$ does not exist. Such a receipt leaves $j$ pending. It cannot be selected in line~\ref{step:interval:pending-pick}, which would bring her utility to at least $b$, or in line~\ref{step:interval:queue-pick}, which selects an active agent. It is therefore assigned by the score comparison in lines~\ref{step:interval:score-rule}--\ref{step:interval:score-pick}. Agent $i$'s score is at least $v_i(g)$, whereas $j$'s score is $\sqrt Q\,v_j(g)$, so $v_i(g)\le\sqrt Q\,v_j(g)$. These receipts have total value less than $b$ to $j$, and hence less than $\sqrt Q\,b=T$ to $i$.

Next consider goods received by $j$ while she is active and leaving her below $T$. These are also assigned in lines~\ref{step:interval:score-rule}--\ref{step:interval:score-pick}, since selection in line~\ref{step:interval:queue-pick} would bring her utility to at least $T$. Agent $i$'s score is at least $v_i(g)$, and $j$'s score is $v_j(g)$, so $v_i(g)\le v_j(g)$. These receipts have total value less than $T$ to $j$, and therefore also to $i$.

Finally, consider a retained threshold-crossing good. If $B_j$ precedes $B_i$, the only possible retained crossing is $B_j$, with $B_j\ne D_j$. Both agents were pending at that time, so lines~\ref{step:interval:pending-pick} and~\ref{step:interval:score-pick} give $v_i(B_j)\le v_j(B_j)<T$. If $B_i$ precedes $B_j$, a retained crossing must be a distinct $D_j$. Both agents are active when it arrives. Since $j$ receives it, the condition in line~\ref{step:interval:pending-test} is false. If $v_i(D_j)\ge T$, lines~\ref{step:interval:queue-test}--\ref{step:interval:queue-pick} would select an eligible agent no later than $i$ in $\mathcal L$, and could not select $j$. Hence $v_i(D_j)<T$.

These three groups exhaust $j$'s receipts after the deletion specified in the table, and their total value to $i$ is less than $3T$. Agent $i$'s own bundle is unchanged, so all remaining goods have total value at most $u_i+3(n-1)T$ to her. The table deletes at most $n-1$ goods, and Lemma~\ref{lem:deletion} again gives a remaining value of at least $\mu_i$, proving the second bound.
\end{proof}

\begin{theorem}[Two-threshold guarantee]\label{r:5.7}
On an instance with maximum interval width $Q$, Algorithm~\ref{alg:two-threshold} guarantees
\[
v_i(A_i)\ge
\frac{\mu_i}{1+3(n-1)\sqrt Q}
\qquad(i\in N).
\]
For every $n\ge2$ and $Q\ge1$, this bound is attained by an instance of width $Q$.
\end{theorem}
\begin{proof} Consider an agent $i$ with $L_i>0$, and write $r=1/[1+3(n-1)\sqrt Q]$. Then $b=\sqrt Q\,r$, $T=Qr$, and $1\le\mu_i\le Q$. According to her final state,
\[
\begin{aligned}
u_i\ge T:\quad
\frac{u_i}{\mu_i}
&\ge \frac{T}{Q}=r,\\[3pt]
u_i<b:\quad
\frac{u_i}{\mu_i}
&\ge 1-\frac{3(n-1)b}{\mu_i}
\ge 1-3(n-1)b=r,\\[3pt]
b\le u_i<T:\quad
\frac{u_i}{\mu_i}
&\ge \frac{u_i}{u_i+3(n-1)T}
\ge \frac{b}{b+3(n-1)T}=r.
\end{aligned}
\]
The last two cases use Lemma~\ref{r:5.6}. Agents with $L_i=0$ have MMS zero, and normalization preserves every utility-to-MMS ratio, proving the guarantee.

For tightness, supply $[1,Q]$ to every agent and fix an agent $i$. Present one good worth $T$ only to $i$. Since $T\ge b$, line~\ref{step:interval:pending-pick} assigns it to $i$, making her inactive. Next present $n-1$ goods worth $Q$ and one good worth $Q-T$, all valued only by $i$. Every other agent remains pending with zero utility, so the candidate sets in lines~\ref{step:interval:pending}--\ref{step:interval:active} exclude $i$, and she receives none of these goods. Finally, present $n$ goods worth $1$ to every other agent and $0$ to $i$. Each other agent has MMS $1$. For $i$, pair the first good with the good worth $Q-T$, and place each of the $n-1$ value-$Q$ goods in a separate bundle. These $n$ bundles all have value $Q$, and her total value is $nQ$, so $\mu_i=Q$. Her final utility is exactly $T$, giving ratio $T/Q=r$.
\end{proof}

Combining Theorems~\ref{r:5.3}, \ref{r:5.4}, and~\ref{r:5.7} gives
\[
\max\left\{
\frac{a_n}{Q},
\frac{1}{1+3(n-1)\sqrt Q}
\right\}
\le R_n(Q)
\le
\min\left\{
\frac{1}{H_n},C_n(Q)
\right\}.
\]
A single policy guarantees the lower bound. If all lower endpoints vanish, it uses the all-zero branch of Algorithm~\ref{alg:two-threshold}. Otherwise, it computes the maximum interval width $Q(I)$ of the instance before the first arrival and runs whichever of Algorithm~\ref{alg:wpt}, as implemented in Theorem~\ref{r:5.3}, and Algorithm~\ref{alg:two-threshold} gives the larger stated guarantee at that width. Since both guarantees are nonincreasing, this policy achieves the displayed lower bound whenever $Q(I)\le Q$.

For every fixed $n\ge2$, these bounds imply $R_n(Q)=\Theta_n(Q^{-1/2})$ as $Q\to\infty$. Their dependence on $n$ does not match in general. Indeed, $kH_k-k<S(k)\le kH_k$, so $S(n-1)=\Theta(n\log n)$. Together with $a_n=\Theta(1/\log n)$, the bounds above yield, throughout $Q\ge S(n-1)+1$,
\[
R_n(Q)
=
\Omega\!\left(
\max\left\{
\frac1{Q\log n},
\frac1{n\sqrt Q}
\right\}
\right),
\qquad
R_n(Q)
=
O\!\left(\frac1{\sqrt{nQ\log n}}\right).
\]
In particular, when $Q\ge n^2$, the stated lower bound has order $1/(n\sqrt Q)$, while the upper bound has order $1/\sqrt{nQ\log n}$. They therefore leave a factor of order $\sqrt{n/\log n}$ as $n\to\infty$. Determining the optimal joint dependence on $n$ and $Q$ remains open.

\section{Partial MMS Information for Goods and Chores}\label{sec:partial}

We now require a guarantee for all agents when exact MMS information is available for only a subset of them.
Before the first item arrives, the algorithm receives a set $K\subsetneq N$, with $k=|K|$, and the exact MMS
value $\mu_i$ of each agent $i\in K$. No MMS information is supplied for agents outside $K$.

For goods, even one missing share precludes a positive MMS approximation guarantee for all agents. This
contrasts with Theorem~\ref{r:4.1}, which guarantees a positive approximation to every member of a
designated set using only the shares of its members.

For chores, additional known shares can improve the achievable approximation. For $1\le k<n$, the optimal
approximation factor is $n/k$ whenever $2k\le n+1$. For larger $k<n$, our algorithm guarantees a factor
below $2$, while the lower and upper bounds leave a gap.

\subsection{Goods: One Missing Share Suffices for Impossibility}\label{sec:partial-goods}

\begin{theorem}[Impossibility for goods with a missing share]\label{r:6.1}
Let $n\ge2$ and fix $K\subsetneq N$. For every $\alpha>0$ and every deterministic online algorithm, there is
a finite goods instance on which some agent $i$ receives $v_i(A_i)<\alpha\mu_i$. This holds even when the
number of goods is announced in advance and every agent in $K$ announces both MMS $1$ and total value $n$.
\end{theorem}

We assign a nonnegative weight to each item. These weights will define the same valuation or cost function
for all agents in a specified set. The following lemma increases the weights within each short sequence of
arrivals, making its last item account for almost all of its total weight. It also ensures that the
completed input can be partitioned into $n$ bundles of weight $1$ and has a length fixed in advance. For a
set $X$ of items, write $w(X)=\sum_{g\in X}w(g)$.

\Needspace{16\baselineskip}
\begin{lemma}[Item weights and completion]\label{r:6.2}
Fix integers $n\ge2$ and $D\ge1$, a nonempty set $S\subseteq N$, and $\varepsilon>0$. Consider an adaptive
rule that presents items in rounds. Each round consists of between one and $D$ consecutive items and ends
immediately upon its first allocation to $S$, if one occurs. If a round ends without an allocation to $S$,
no further rounds are started.

One can assign a nonnegative weight $w(g)$ to every item, choose when to stop starting new rounds, and
append completion items so that:

\begin{enumerate}
\item If every round ends with an allocation to $S$, then the agents in $S$ receive total weight greater
than $n-\varepsilon$.
\item On every terminal branch, the entire input can be partitioned into $n$ bundles of weight exactly $1$.
\item Every branch can be padded with zero-weight items to the same finite length $m$, determined by
$n,D,\varepsilon$ before the first arrival.
\end{enumerate}

The weights are specified before each item is allocated. For agents whose valuations or costs are not
defined by these weights, completion and padding items may have value or cost zero.
\end{lemma}

\begin{proof}
Choose an integer $R\ge3$ such that $(n+2)/R<\varepsilon$. Give the $t$-th item of each round weight
\[
w_t=R^{\,t-D-1},
\qquad t\in[D].
\]
The total weight of a round is at most
\[
\sum_{t=1}^{D}w_t
=\frac{1-R^{-D}}{R-1}
<\frac{2}{R}.
\]
Moreover, writing $W_t=\sum_{\ell=1}^{t}w_\ell$, we have
\[
W_t-w_t=\frac{W_t-w_1}{R}<\frac{W_t}{R}.
\]
Thus, when a round ends at its first allocation to $S$, the weight allocated outside $S$ during that round
is less than $1/R$ of the round's total weight.

Let $W$ denote the total weight presented so far, initially zero. Start a new round whenever $n-W\ge2/R$,
unless a previous round ended without an allocation to $S$. Since each round has weight less than $2/R$, the
total weight never exceeds $n$. Every item presented during the rounds has weight at least $R^{-D}$, so only
finitely many items, and hence finitely many rounds, can occur.

When the rounds stop, append items of weight $R^{-D}$ until the total weight is exactly $n$. This is
possible because every weight presented during the rounds is an integer multiple of $R^{-D}$, and therefore
so is the remaining amount $n-W$.

To obtain the required partition, initially regard each positive-weight item as a separate bundle. Every
bundle has weight in
\[
\{R^{-D},R^{-(D-1)},\ldots,R^{-1}\}.
\]
For $\ell=D,D-1,\ldots,1$, merge every $R$ bundles of weight $R^{-\ell}$ into one bundle of weight
$R^{-(\ell-1)}$. At each stage, all larger bundle weights and the total weight $n$ are integer multiples of
$R^{-(\ell-1)}$. The number of bundles of weight $R^{-\ell}$ is therefore divisible by $R$, so none remain
unmerged at that level. After the final stage, there are exactly $n$ bundles of weight $1$.

Every positive-weight item has weight at least $R^{-D}$, and the total weight is $n$. Hence the number of
such items is at most
\[
m=nR^D.
\]
Padding with zero-weight items gives exactly $m$ items on every branch. This number is fixed before the
first arrival, and the padding items can be added to the unit-weight bundles without changing their weights.

Finally, suppose every round ends with an allocation to $S$. Summing the preceding bound over all rounds,
whose combined weight is at most $n$, shows that the total weight allocated outside $S$ during the rounds is
less than $n/R$. The rounds then stop only because $n-W<2/R$, so all completion items together have weight
less than $2/R$. Even if every completion item is allocated outside $S$, the final weight received outside
$S$ is less than
\[
\frac{n}{R}+\frac{2}{R}
=\frac{n+2}{R}
<\varepsilon.
\]
Since the completed input has total weight $n$, the agents in $S$ receive more than $n-\varepsilon$.

The construction uses only the preceding allocations and the current position within a round. Completion and
padding concern only the item weights, so values or costs not required to equal these weights may be set to
zero on the appended items.
\end{proof}

\begin{proof}[Proof of Theorem~\ref{r:6.1}]
Fix a deterministic online algorithm and $\alpha>0$, and choose an agent $B\in N\setminus K$. Apply
Lemma~\ref{r:6.2} with
\[
S=\{B\},\qquad D=n,\qquad 0<\varepsilon<\alpha.
\]
Announce the resulting length $m$, together with MMS $1$ and total value $n$ for every agent in $K$.

For every agent $i\ne B$, set $v_i(g)=w(g)$ throughout the construction. To define $B$'s values, let $u_B$
be her accumulated utility at the beginning of a round and put
\[
H=1+\frac{u_B}{\alpha}.
\]
Every good in that round is worth $H$ to $B$. End the round as soon as she receives a good. If she receives
none of the first $n$ goods, end the round and stop starting new rounds. All completion and padding goods
have value zero to $B$.

This rule satisfies the conditions of Lemma~\ref{r:6.2}. For each $i\ne B$, the lemma provides a partition
into $n$ bundles worth exactly $1$, so $\mu_i\ge1$. Her total value is $n$, which also gives $\mu_i\le
v_i(M)/n=1$. Consequently,
\[
\mu_i=1,\qquad v_i(M)=n
\qquad (i\ne B),
\]
and every announcement concerning $K$ is satisfied.

\textbf{Case 1: $B$ receives no good in some round.} Let $u_B$ and $H$ be their values at the beginning of
that round. Its $n$ goods are each worth $H$ to $B$. Placing one in each of $n$ bundles and distributing all
remaining goods arbitrarily gives $\mu_B\ge H$. She receives nothing during the round, and every subsequent
good has value zero to her. Therefore,
\[
v_B(A_B)=u_B<\alpha H\le\alpha\mu_B.
\]

\textbf{Case 2: Every round ends with a receipt by $B$.} Lemma~\ref{r:6.2} gives $w(A_B)>n-\varepsilon$.
Since every other agent's valuation equals the weight function and the entire input has weight $n$,
\[
\sum_{i\ne B}v_i(A_i)
=\sum_{i\ne B}w(A_i)
=n-w(A_B)
<\varepsilon
<\alpha.
\]
All summands are nonnegative, so every $i\ne B$ receives $v_i(A_i)<\alpha=\alpha\mu_i$. Such an agent exists
because $n\ge2$.

Each good's entire value vector is specified before its recipient is chosen. For the fixed deterministic
algorithm, the construction can therefore be simulated into a finite input sequence. Lemma~\ref{r:6.2}
ensures that its length and all announced quantities agree with the initial information.
\end{proof}

Together with Theorem~\ref{r:3.1}, this shows that, in this information model, a positive MMS approximation
guarantee for all agents is possible exactly when every agent's share is supplied.

\subsection{Chores: Guarantees from Partial MMS Information}\label{sec:partial-chores}

We retain the online arrival and allocation rules, now with nonnegative additive costs $c_i$. Agent $i$'s
MMS for chores is
\[
\mu_i=\min_{\mathcal P\in\Pi_n(M)}\max_{B\in\mathcal P}c_i(B).
\]
An approximation factor $\beta$ requires $c_i(A_i)\le\beta\mu_i$ for every agent $i$. Smaller factors are
better.

Two elementary inequalities will be useful:
\[
c_i(g)\le\mu_i\quad(g\in M),
\qquad
c_i(M)\le n\mu_i.
\]
Indeed, in a partition attaining $\mu_i$, every item belongs to a bundle of cost at most $\mu_i$, and the
total cost of the $n$ bundles is at most $n\mu_i$. In particular, any agent can receive one chore without
exceeding her MMS, even when her share is unknown.

Let $\beta^\star(n,k)$ be the infimum of the approximation factors achievable for all $n$ agents by
deterministic online algorithms supplied with the exact shares of a fixed set $K$ of size $k$.

\begin{theorem}[Bounds for chores with partial MMS information]\label{r:6.3}
For $n\ge2$ and $1\le k<n$,
\[
\max\left\{\frac nk,\frac32\right\}
\le
\beta^\star(n,k)
\le
\begin{cases}
\dfrac nk,
& 2k\le n+1,\\[6pt]
2-\dfrac1{\lceil(n+1)/2\rceil},
& 2k>n+1.
\end{cases}
\]
Consequently, $\beta^\star(n,k)=n/k$ whenever $2k\le n+1$. Both lower bounds hold even when the number of
chores and the total cost of every agent in $K$ are also announced in advance.
\end{theorem}

\paragraph{The allocation algorithm.} Algorithm~\ref{alg:partial-chores} selects $j$ of the $k$ agents with
known MMS values to receive multiple chores, keeping each selected agent's cost within a prescribed multiple
of her MMS. Each remaining agent receives at most one chore, which costs her at most her own MMS. While an
unused agent remains outside the selected set, if a cheapest active agent cannot accept the current chore
within the prescribed limit, an unused agent receives it instead and the selected agent becomes inactive.
Once all outside agents have been used, the algorithm continues among selected agents who can accept the
current chore within the limit. The analysis shows that at least one such agent always remains.

Let $J$ denote the selected set. When the known shares are positive, use $\mu_i$ as the cost unit for each
$i\in J$, retaining the notation $c_i$. Thus $c_i(g)\le1$ and $c_i(M)\le n$. Set $b=\max\{n/j,2-1/j\}$, and
let $u_i$ denote the normalized cost of the chores assigned to agent $i$ so far.

\begin{algorithm}[H]
\caption{Allocation with Partial MMS Information}\label{alg:partial-chores}
\begin{algorithmic}[1]
\Require Agents $N$, a known set $K$ with $1\le |K|=k<n$, and the shares $(\mu_i)_{i\in K}$.
\If{some $i\in K$ has $\mu_i=0$}
  \State Assign every arriving chore to the smallest such $i$ and \textbf{return}.
\EndIf
\State $j\gets\min\{k,\lceil(n+1)/2\rceil\}$.\linelabel{ln:partial-j}
\State $b\gets\max\{n/j,2-1/j\}$.
\State Let $J$ consist of the $j$ smallest-index agents in $K$.
\State Use $\mu_i$ as the cost unit for each $i\in J$.\linelabel{ln:partial-units}
\State $H\gets J$, $U\gets N\setminus J$, and $u_i\gets0$ for every $i\in J$.
\For{each arriving chore $g$}
  \If{$U\ne\varnothing$}
    \State Choose $h\in H$ minimizing $c_h(g)$, breaking ties by smallest index.\linelabel{ln:partial-choose}
    \If{$u_h+c_h(g)>b$}\linelabel{ln:partial-test}
      \State Assign $g$ to the smallest-index agent in $U$ and remove her from $U$.
      \State $H\gets H\setminus\{h\}$.\linelabel{ln:partial-divert}
      \State \textbf{continue} to the next arrival.
    \EndIf
  \Else
    \State $H\gets\{i\in H:u_i+c_i(g)\le b\}$.\linelabel{ln:partial-filter}
    \State Choose $h\in H$ minimizing $c_h(g)$, breaking ties by smallest index.\linelabel{ln:partial-choose-after}
  \EndIf
  \State Assign $g$ to $h$ and set $u_h\gets u_h+c_h(g)$.
\EndFor
\end{algorithmic}
\end{algorithm}

\begin{proof}[Proof of the upper bound in Theorem~\ref{r:6.3}]
If a known agent has zero MMS, then $c_i(M)\le n\mu_i=0$. Assigning every chore to her therefore satisfies
the guarantee for all agents. Otherwise, consider Algorithm~\ref{alg:partial-chores} with an arbitrary
integer $1\le j\le k$ in line~\ref{ln:partial-j} and threshold $b=\max\{n/j,2-1/j\}$. We first prove its
guarantee and then optimize $j$.

Suppose, for a contradiction, that the active set $H$ becomes empty for the first time while processing a
chore $g$. If line~\ref{ln:partial-filter} removes several agents, order those removals arbitrarily. Let $i$
be the last agent removed, and let $P_h$ denote the bundle received by each $h\in J$ before her removal. In
particular,
\begin{equation}\label{eq:partial-last}
c_i(P_i)+c_i(g)>b.
\end{equation}

Since the active set only shrinks, agent $i$ was a candidate whenever an earlier chore $x$ was assigned to
an agent $h\in J\setminus\{i\}$. The choice in line~\ref{ln:partial-choose} or
line~\ref{ln:partial-choose-after} therefore gives $c_i(x)\ge c_h(x)$. Summing over the chores received by
$h$, we obtain
\begin{equation}\label{eq:partial-bundle}
c_i(P_h)\ge c_h(P_h).
\end{equation}

Among the other $j-1$ agents in $J$, exactly $d=\min\{n-j,j-1\}$ were removed in
line~\ref{ln:partial-divert}. To see this, suppose first that the final removal also occurs in
line~\ref{ln:partial-divert}. Then all earlier removals occurred in that line, since
line~\ref{ln:partial-filter} is used only after $U$ becomes empty. Thus all $j-1$ other agents were removed
in line~\ref{ln:partial-divert}, and $n-j\ge j$. If the final removal occurs in
line~\ref{ln:partial-filter}, all $n-j$ agents outside $J$ have already received their one chore. Each such
assignment removed one selected agent in line~\ref{ln:partial-divert}, so exactly $n-j\le j-1$ other
selected agents were removed there.

For each $h\ne i$ removed in line~\ref{ln:partial-divert}, let $x_h$ be the chore assigned outside $J$ when
$h$ was removed. Since line~\ref{ln:partial-choose} selected $h$ while $i$ was still active, $c_i(x_h)\ge
c_h(x_h)$. Combining this inequality with \eqref{eq:partial-bundle} and the condition $u_h+c_h(x_h)>b$
that held in line~\ref{ln:partial-test} gives
\begin{equation}\label{eq:partial-divert}
c_i(P_h)+c_i(x_h)
\ge c_h(P_h)+c_h(x_h)
>b.
\end{equation}
For each of the remaining $j-1-d$ agents $h$, removal in line~\ref{ln:partial-filter} was triggered by some
chore $x$ satisfying $c_h(P_h)+c_h(x)>b$. Using $c_h(x)\le1$ and \eqref{eq:partial-bundle}, we obtain
\begin{equation}\label{eq:partial-filter}
c_i(P_h)\ge c_h(P_h)>b-1.
\end{equation}
For these agents, we count only their received bundles, so the same chore may trigger several removals
without being counted repeatedly.

The counted groups are pairwise disjoint. For each $h\in J\setminus\{i\}$ removed in
line~\ref{ln:partial-divert}, the group consists of $P_h$ and the distinct chore $x_h$ assigned outside $J$.
For each other agent $h\ne i$, the group consists only of $P_h$. None contains a chore in $P_i$ or the
current chore $g$.

In the sum below, the first term comes from $P_i\cup\{g\}$ by \eqref{eq:partial-last}. The second term
accounts for the $d$ groups in \eqref{eq:partial-divert}, each costing more than $b$, and the third accounts
for the remaining $j-1-d$ bundles in \eqref{eq:partial-filter}, each costing more than $b-1$. Hence,
\[
\begin{aligned}
c_i(M)
&>b+db+(j-1-d)(b-1)\\
&=jb-(j-1-d)\\
&=\max\{n,2j-1\}-\max\{0,2j-1-n\}\\
&=n,
\end{aligned}
\]
contradicting $c_i(M)\le n$. The active set therefore never becomes empty.

When $U\ne\varnothing$, the condition in line~\ref{ln:partial-test} diverts any chore that would raise the
chosen agent's cost above $b$. Once $U=\varnothing$, line~\ref{ln:partial-filter} retains only agents who
can accept the chore within $b$. Thus each agent in $J$ has final normalized cost at most $b$. Every agent
outside $J$ receives at most one chore, which costs her at most her MMS. Since $b\ge1$, the factor is $b$ for all agents.

It remains to optimize $j$. The function
\[
f(j)=\max\left\{\frac nj,2-\frac1j\right\}
\]
equals the decreasing term $n/j$ when $2j\le n+1$, and the increasing term $2-1/j$ when $2j\ge n+1$. For odd
$n$, the two terms meet at the integer $(n+1)/2$. For even $n=2h$, the two neighboring integers satisfy
$f(h)=2$ and $f(h+1)=2-1/(h+1)<2$. The minimizing feasible integer is therefore
$j=\min\{k,\lceil(n+1)/2\rceil\}$. Substituting this choice gives the stated upper bound.
\end{proof}

The geometric construction in Lemma~\ref{r:6.2} and the induction below adapt ideas from the lower-bound
constructions of Seddighin and Seddighin~\cite{seddighin2025} and Song et al.~\cite{song2026}
(extended version). We give a self-contained proof that also preserves the announced shares,
totals, and input length.

\paragraph{Proof overview.} We construct the instance by inductively enlarging the set of possible
recipients, starting with one agent whose MMS is unknown. When a new set of recipients is added, we
repeatedly run the old construction, ending each run at its first allocation to the new set. If a run
finishes entirely within the old set, scaling its costs sufficiently preserves the violation despite the
chores presented earlier. Otherwise, Lemma~\ref{r:6.2} forces the new set to receive total cost close to
$n$, while each of its members has MMS $1$. We add the known set $K$ in the final step, which ensures that
its announced shares and total costs remain valid.

\begin{proof}[Proof of the $n/k$ lower bound in Theorem~\ref{r:6.3}]
Fix $1\le k<n$, a known set $K\subsetneq N$ of size $k$, and $0<\beta<n/k$. The value of $\beta$ remains
fixed throughout the proof.

We construct finite arrival trees for restricted sets of possible recipients. Each internal node specifies
the cost vector of the next chore before its recipient is chosen, and each outgoing edge is labeled by a
possible recipient. Following that edge records the allocation of the chore to that agent. A root-to-leaf
path therefore specifies a complete sequence of chores and their recipients, with the leaf marking the end
of the sequence. Every MMS value is computed using $n$ bundles, regardless of how many agents are permitted
to receive chores.

The induction maintains the following property: at every leaf, some permitted recipient has received cost
strictly greater than $\beta$ times her MMS for all chores on that path.

For the base case, choose an agent $B\in N\setminus K$ and allow only $B$ to receive chores. Present $n$
chores, each of cost $1$ to her. She receives cost $n$, while her MMS is $1$, so the required violation
follows from $\beta<n$. This gives a finite tree with one root-to-leaf path.

Suppose that a finite tree $\mathcal T_O$ satisfying the induction property has already been constructed for
a nonempty recipient set $O$. Let $D$ be the maximum number of chores on a root-to-leaf path in $\mathcal
T_O$. For each leaf $L$, let $C_i(L)$ be the cost received by agent $i\in O$ along the path to $L$, and let
$\nu_i(L)$ be her MMS for all chores on that path. Both quantities use the costs specified in the old tree
$\mathcal T_O$. Define
\[
\Delta
=
\min_{L\in\operatorname{Leaves}(\mathcal T_O)}
\max_{i\in O}
\bigl(C_i(L)-\beta\nu_i(L)\bigr)
>0.
\]
The minimum is over all leaves of this already constructed tree. It is positive because the tree has
finitely many leaves and the induction hypothesis guarantees a strict violation at each leaf.

We now add a nonempty set $S\subseteq N\setminus O$ satisfying $|S|\beta<n$. Set
$\varepsilon=(n-|S|\beta)/2>0$, and apply Lemma~\ref{r:6.2} with recipient set $S$, round length bound $D$,
and parameter $\varepsilon$. Every agent in $S$ assigns to each chore the weight supplied by the lemma.

Start rounds according to Lemma~\ref{r:6.2}. Each round runs a fresh copy of $\mathcal T_O$. At the start of
each round, let $P$ be the maximum total cost that any agent in $O$ assigns to all previously presented
chores. Multiply every cost of every agent in $O$ in the new copy by
\[
\lambda=1+\frac{\beta P}{\Delta}.
\]
This scale remains fixed throughout the round. Starting at the root of the copy, present the chore specified
by the current node. If its recipient belongs to $O$, follow the edge labeled by that recipient. If its
recipient belongs to $S$, end the round immediately. If a leaf is reached without any allocation to $S$, end
the round and start no further rounds. Thus, each round follows a path in the old tree until its first
allocation to $S$ or until the old construction finishes, and contains at most $D$ chores.

When the rounds stop, append the completion and padding chores supplied by Lemma~\ref{r:6.2}. These chores
have cost zero to every agent in $O$. We verify the induction property in two cases.

\textbf{Case 1: A round reaches a leaf of $\mathcal T_O$ without allocating to $S$.} Let $L$ be that leaf,
and choose $i\in O$ such that
\[
C_i(L)-\beta\nu_i(L)\ge\Delta.
\]
During this round, agent $i$ receives cost $\lambda C_i(L)$. An optimal $n$-bundle partition of the round's
chores has maximum cost $\lambda\nu_i(L)$. Add all previously presented chores to one bundle of that
partition. Their total cost to $i$ is at most $P$, and all subsequent completion and padding chores cost her
zero. Consequently, her MMS for the full instance satisfies
\[
\mu_i\le\lambda\nu_i(L)+P.
\]
Her earlier receipts have nonnegative cost, so
\[
\begin{aligned}
c_i(A_i)-\beta\mu_i
&\ge \lambda C_i(L)-\beta\bigl(\lambda\nu_i(L)+P\bigr)\\
&=\lambda\bigl(C_i(L)-\beta\nu_i(L)\bigr)-\beta P\\
&\ge\lambda\Delta-\beta P\\
&=\Delta>0.
\end{aligned}
\]
Thus agent $i$ violates the proposed guarantee in the full instance. The choice of $\lambda$ ensures that
the increase in her MMS caused by earlier chores cannot eliminate the violation.

\textbf{Case 2: Every round ends with an allocation to $S$.} Lemma~\ref{r:6.2} guarantees
\[
\sum_{a\in S}c_a(A_a)>n-\varepsilon>|S|\beta.
\]
For each $a\in S$, the lemma also gives total cost $n$ and a partition into $n$ bundles of cost exactly $1$.
The partition gives $\mu_a\le1$, while the average bundle cost gives $\mu_a\ge1$. Hence $\mu_a=1$, and the
displayed inequality implies that at least one agent in $S$ receives cost greater than $\beta\mu_a$.

The new construction therefore has a strict violation on every terminal branch. Lemma~\ref{r:6.2} bounds its
total length independently of the allocation decisions, and each node has finitely many possible recipients.
It consequently defines a finite arrival tree for $O\cup S$, completing the induction step. On every
terminal branch, each newly added agent in $S$ has MMS $1$ and total cost $n$.

Starting from $B$, add the remaining agents in $N\setminus K$ one at a time, and then add the entire set $K$
in a single final extension. Each singleton extension is valid because $\beta<n$, and the final extension is
valid because $k\beta<n$. Since $K$ is added last, its costs are not rescaled in any subsequent extension.

In that final extension, Lemma~\ref{r:6.2} supplies a common input length $m$ and ensures that every agent
in $K$ has MMS $1$ and total cost $n$ on every terminal branch. These quantities are determined before
allocation begins and can all be announced in advance. Every cost vector is specified before its recipient
is chosen. For any fixed deterministic algorithm receiving these announcements, following its choices
through the final tree yields a finite instance with a strict violation. Since this holds for every
$0<\beta<n/k$, we conclude that $\beta^\star(n,k)\ge n/k$.
\end{proof}

\begin{proof}[Proof of the $3/2$ lower bound in Theorem~\ref{r:6.3}]
Fix a deterministic online algorithm and choose an agent $B\in N\setminus K$. Announce $2n$ chores and, for
every agent in $K$, MMS $1$ and total cost $n$.

Every chore has cost $1/2$ to each agent $i\ne B$, including any padding chores introduced below. Thus,
every such agent has total cost $n$, and pairing the $2n$ chores gives an $n$-bundle partition with cost $1$
per bundle. Consequently, $\mu_i=1$ for every $i\ne B$.

We first present a prefix of at most $2n-1$ chores. Before $B$ receives her first chore, the $t$th prefix
chore has cost $2^{t-1}$ to her. Once $B$ receives her first chore, let $H$ denote its cost and set her cost
for every subsequent prefix chore to $H/2$. Stop the prefix immediately if $B$ receives a second chore or
another agent receives a third chore.

For any such prefix containing $B$'s first receipt, that chore has cost $H$, while every other chore costs
her at most $H/2$. Indeed, earlier chores have costs at most $H/2$ by the geometric construction, and later
prefix chores have cost exactly $H/2$. There are at most $2n-2$ other chores. Place the chore of cost $H$
alone and partition the remaining chores into at most $n-1$ bundles containing at most two chores each.
Adding empty bundles if necessary gives an $n$-bundle partition with maximum cost at most $H$. Since one
chore costs $H$, the MMS of $B$ for this prefix is exactly $H$.

\textbf{Case 1: The prefix stops because one of the two stopping conditions is met.} Append enough padding
chores to reach the announced total of $2n$ chores. Each padding chore costs $B$ zero and every other agent
$1/2$.

If an agent $i\ne B$ has received three chores, then
\[
c_i(A_i)\ge\frac32=\frac32\mu_i.
\]
Otherwise, $B$ has received two prefix chores, of costs $H$ and $H/2$. The padding chores have cost zero to
her, so her MMS for the full instance remains $H$. Hence
\[
c_B(A_B)=H+\frac H2=\frac32\mu_B.
\]

\textbf{Case 2: Neither stopping condition is met after $2n-1$ prefix chores.} Agent $B$ has received at
most one chore, and every other agent has received at most two. Since $2n-1=1+2(n-1)$, these bounds must all
hold with equality. Thus, $B$ has received exactly one chore of cost $H$, and every other agent has received
exactly two chores of total cost $1$.

Present one final chore $g$ with
\[
c_B(g)=2H,
\qquad
c_i(g)=\frac12\quad(i\ne B).
\]
The prefix admits an $n$-bundle partition with maximum cost $H$, as established above. Merge any two bundles
of that partition, obtaining $n-1$ bundles of cost at most $2H$, and place $g$ alone in the remaining
bundle. This gives $\mu_B\le2H$, while $c_B(g)=2H$ gives the reverse inequality. Therefore $\mu_B=2H$.

If $g$ is assigned to $B$, then
\[
c_B(A_B)=H+2H=\frac32\mu_B.
\]
If it is assigned to another agent $i$, then
\[
c_i(A_i)=1+\frac12=\frac32\mu_i.
\]

Every branch contains exactly $2n$ chores and satisfies all announced shares and total costs. Each chore's
cost vector is fixed before its recipient is chosen, so the construction yields a finite input sequence for
the fixed deterministic algorithm. In every case, some agent receives cost at least $3/2$ times her MMS.
Thus $\beta^\star(n,k)\ge3/2$.
\end{proof}

When $2k\le n+1$, the algorithmic factor $n/k$ matches the lower bound, determining exactly how additional
known shares improve the optimal guarantee. For $2k>n+1$, the algorithm uses $\lceil(n+1)/2\rceil$ known
shares and achieves $2-1/\lceil(n+1)/2\rceil$, while the lower bound remains $\max\{n/k,3/2\}$. Determining
the optimal dependence on $k$ in this range remains open. Finally, the inequalities
$n/k\le\beta^\star(n,k)\le\max\{n/k,2\}$ show that a constant approximation independent of $n$ is achievable
precisely when $k=\Omega(n)$.

\paragraph{Known total costs.} For $n\ge3$, the factor $2-1/\lceil(n+1)/2\rceil$ is also achievable when
only the total costs of any $\lceil(n+1)/2\rceil$ agents are known. A known zero total is handled by
assigning all chores to that agent. Otherwise, replace the MMS normalization in line~\ref{ln:partial-units}
of Algorithm~\ref{alg:partial-chores} by scaling each selected cost function $c_i$ by $n/c_i(M)$. In these units, use the capped costs $\bar
c_i(g)=\min\{c_i(g),1\}$ throughout the allocation. These costs satisfy $\bar c_i(g)\le1$ and $\bar
c_i(M)\le n$, so the upper-bound analysis applies unchanged. Moreover, $\mu_i\ge c_i(M)/n=1$ and $c_i(g)\le\mu_i$
imply $c_i(g)\le\mu_i\bar c_i(g)$. Summing over the chores assigned to each selected agent gives
\[
c_i(A_i)
\le \mu_i\bar c_i(A_i)
\le \left(2-\frac{1}{\lceil(n+1)/2\rceil}\right)\mu_i.
\]
Every other agent receives at most one chore, whose cost is at most her MMS. This improves the $2-1/n$
guarantee of Zhou et al.~\cite{zhou2023}, which assumes that every agent's total cost is known.

\section{Conclusion}\label{sec:conclusion}

We studied the power of MMS information in online fair division, examining how achievable guarantees depend on the number of agents to be protected and on the accuracy and availability of the information. Exact MMS information enables positive guarantees for all agents, and protecting fewer agents can improve the guarantee, reaching full MMS for up to $\lceil n/2\rceil$ agents. With inexact information, the direction of an estimate and the availability of both interval endpoints affect how guarantees deteriorate with uncertainty. Partial information also reveals a distinction between goods and chores: missing share information can rule out positive guarantees for goods, whereas knowing more shares can improve the approximation for chores.

With both endpoints of each MMS interval supplied, the optimal joint dependence of $R_n(Q)$ on $n$ and $Q$ remains unresolved. Determining this dependence would clarify how the number of agents and information uncertainty jointly constrain online fairness. More broadly, it would be interesting to investigate other forms of limited information about future goods and their implications for online fair division. Which types of information are sufficient for strong fairness guarantees, and how do these guarantees depend on the information supplied?

\begingroup
\raggedright
\bibliographystyle{mms-plain}
\bibliography{references}
\endgroup
\clearpage
\appendix
\section{Omitted Proofs for Section~\ref{sec:population}}\label{app:population}

\begin{proof}[Proof of Theorem~\ref{r:4.4}]
The first three inequalities follow from Theorems~\ref{r:4.1} and~\ref{r:4.2}. It remains to compare $U_{n,p}$ with $a_{n,p}$ and prove sharpness.

If $a_{n,p}=1$, the comparison is immediate. Otherwise, put $z=1/a_{n,p}-1>0$ and $D=D_{n,p}=H_n-H_q$, where $q=n-p$. Rewriting the defining equation for $a_{n,p}$, with $j=q+i$, gives
\[
\sum_{j=q+1}^{n}\frac1{q+1+jz}=1.
\]
We compare this sum with an integral over $[0,D]$. For $j=q+1,\ldots,n$, let $s_j=\sum_{k=q+1}^{j-1}1/k$. The intervals $[s_j,s_j+1/j]$ partition $[0,D]$, and integral comparison gives $s_j\ge\log(j/(q+1))$. Since $f_z(s)=1/(z+e^{-s})$ is increasing,
\[
\int_{s_j}^{s_j+1/j}f_z(s)\,ds
\ge\frac1j f_z(s_j)
\ge\frac1j f_z\left(\log\frac{j}{q+1}\right)
=\frac1{q+1+jz}.
\]
Summing over $j$ yields
\[
1
\le\int_0^D\frac{ds}{z+e^{-s}}
=\frac1z\log\frac{1+ze^D}{1+z}.
\]
Rearranging, we obtain
\[
D\ge d(z),
\qquad
d(z)=\log\left(e^z+\frac{e^z-1}{z}\right).
\]

The identity
\[
d(z)=\log\left(e^z+\int_0^1e^{tz}\,dt\right)
\]
extends $d$ continuously to $z=0$, with $d(0)=\log2$. It also shows that $d$ is strictly increasing and tends to infinity. Thus $d(z_\star)=1$ has a unique positive solution.

We next show that $(1+z)/d(z)$ is strictly decreasing for $z\ge0$. Write $g(z)=e^z+\int_0^1e^{tz}\,dt$, so that $d(z)=\log g(z)$. By Cauchy--Schwarz,
\[
\begin{aligned}
(g'(z))^2
&=\left(e^z+\int_0^1t e^{tz}\,dt\right)^2\\
&\le
\left(e^z+\int_0^1e^{tz}\,dt\right)
\left(e^z+\int_0^1t^2e^{tz}\,dt\right)\\
&=g(z)g''(z).
\end{aligned}
\]
Consequently, $d''(z)=(g(z)g''(z)-(g'(z))^2)/g(z)^2\ge0$. Moreover, $d'(0)=3/4$, and
\[
\frac{d}{dz}\bigl(d(z)-(1+z)d'(z)\bigr)
=-(1+z)d''(z)\le0.
\]
It follows that $d(z)-(1+z)d'(z)\le\log2-3/4<0$. This is the numerator of the derivative of $(1+z)/d(z)$, proving the claimed monotonicity.

Using $D\ge d(z)$, we now have
\[
\frac{U_{n,p}}{a_{n,p}}
=
\frac{1+z}{\max\{1,D\}}
\le
\frac{1+z}{\max\{1,d(z)\}}.
\]
For $0\le z\le z_\star$, the last expression equals $1+z$ and is increasing. For $z\ge z_\star$, it equals $(1+z)/d(z)$ and is decreasing. Its maximum is therefore $1+z_\star=\gamma$.

To prove sharpness, consider a sequence with $p/n\to\rho\in(1/2,1)$. For every fixed $y>0$, the defining finite sum converges as a Riemann sum, giving
\[
\begin{aligned}
\sum_{j=q+1}^{n}\frac1{q+1+jy}
&=
\frac1n\sum_{j=q+1}^{n}
\frac1{(q+1)/n+(j/n)y}\\
&\longrightarrow
\int_{1-\rho}^{1}\frac{dx}{1-\rho+xy}\\
&=
\frac1y\log\frac{1-\rho+y}{(1-\rho)(1+y)}.
\end{aligned}
\]
The limiting integral is strictly decreasing in $y$, has value $\rho/(1-\rho)>1$ at $y=0$, and tends to zero. Let $z_\rho>0$ be its unique intersection with $1$. Rearranging its defining equation gives
\[
d(z_\rho)=-\log(1-\rho).
\]
For any fixed $\varepsilon\in(0,z_\rho)$, the limiting integral is greater than $1$ at $z_\rho-\varepsilon$ and less than $1$ at $z_\rho+\varepsilon$. The finite sums have the same inequalities for sufficiently large $n$. Since each finite sum is strictly decreasing, its root lies between these two points. Hence
\[
a_{n,p}\longrightarrow\frac1{1+z_\rho},
\qquad
D_{n,p}\longrightarrow-\log(1-\rho).
\]

Taking $q=\lfloor n/e\rfloor$ gives $\rho=1-e^{-1}$, so $z_\rho=z_\star$, $a_{n,p}\to1/\gamma$, and $U_{n,p}\to1$. Thus $U_{n,p}/a_{n,p}\to\gamma$, proving the stated supremum.
\end{proof}

\begin{proof}[Proof of Corollary~\ref{r:4.5}]
Theorems~\ref{r:4.1} and~\ref{r:4.2} imply
\[
\frac1{1+D_{n,p}}
\le A_{\mathrm{des}}(n,p)
\le A(n,p)
\le\frac2{1+D_{n,p}},
\]
which proves the stated order.

\noindent\textit{Proof of (\ref{it:population-full}).} The full-MMS threshold follows from the guarantee in Theorem~\ref{r:4.1} and the strict upper bound in Theorem~\ref{r:4.3}.

\noindent\textit{Proof of (\ref{it:population-constant}).} Integral comparison gives
\[
\log\frac{n+1}{q+1}
\le D_{n,p}
\le\frac1{q+1}+\log\frac n{q+1}.
\]
If $q\ge\varepsilon n$ for some fixed $\varepsilon>0$, then also
\[
D_{n,p}
=\sum_{j=q+1}^{n}\frac1j
\le\int_q^n\frac{dx}{x}
\le\log\frac1\varepsilon.
\]
Theorem~\ref{r:4.1} therefore gives the positive lower bound $1/(1+\log(1/\varepsilon))$. Conversely, suppose that either optimal approximation ratio is at least some fixed $c>0$ for all sufficiently large $n$. Then $A(n,p)\ge c$, and Theorem~\ref{r:4.2} implies $D_{n,p}\le1/c$. The lower integral bound yields
\[
q+1\ge(n+1)e^{-1/c},
\]
so $q=\Omega(n)$.

\noindent\textit{Proof of (\ref{it:population-one}).} Suppose that $(p-n/2)_+=o(n)$. When $p\le\lceil n/2\rceil$, both optimal approximation ratios equal $1$. Along the remaining indices, $(q+1)/p\to1$, so the lower bound $a_{n,p}\ge\min\{1,(q+1)/p\}$ from Theorem~\ref{r:4.1} forces both optimal approximation ratios to tend to $1$. Conversely, if $(p-n/2)_+$ is not $o(n)$, there is a fixed $\varepsilon>0$ and an infinite subsequence on which $p\ge(1/2+\varepsilon)n$. Theorem~\ref{r:4.3} bounds $A(n,p)$ by $1-\Delta_\varepsilon$ on that subsequence. Neither optimal approximation ratio can then converge to $1$.

\noindent\textit{Proof of (\ref{it:population-zero}).} If $q=o(n)$, the integral bounds imply
\[
D_{n,p}\sim\log\frac n{q+1}\longrightarrow\infty.
\]
For sufficiently large $n$, the sharper estimate in Theorem~\ref{r:4.1} and the harmonic upper bound give
\[
\frac1{D_{n,p}+(p-1)/n}
\le A_{\mathrm{des}}(n,p)
\le A(n,p)
\le\frac1{D_{n,p}}.
\]
Since $(p-1)/n\le1$, the two outer quantities are asymptotically equal, proving the claimed asymptotic formula and convergence to zero. If $q$ is not $o(n)$, some infinite subsequence satisfies $q\ge\varepsilon n$ for a fixed $\varepsilon>0$. The positive lower bound established above prevents either optimal approximation ratio from converging to zero.
\end{proof}

\end{document}